\documentclass{article}

\usepackage{graphicx}
\usepackage{booktabs}
\usepackage{amssymb}
\usepackage{tabularx}
\usepackage{array}
\usepackage{subcaption}
\usepackage{longtable} 
\usepackage{xurl}   
\usepackage{hyperref}
\usepackage{makecell}
\usepackage{placeins}
\usepackage{xcolor}
\usepackage{authblk}
\newcommand{\new}[1]{\textcolor{black}{#1}}

\title{Portable Units of Knowledge for Framework-Free Scientific Agent Systems}

\author[1]{Shray Mathur}
\author[1]{Esther H. R. Tsai}
\author[1]{Kevin G. Yager}

\affil[1]{Center for Functional Nanomaterials,
Brookhaven National Laboratory, Upton, NY 11973, USA}

\begin{document}

\maketitle

\begin{abstract}

Building scientific multi-agent systems has traditionally required two kinds of effort: developing the underlying scientific and technical capabilities—tools, workflow knowledge, procedures—and hand-engineering the orchestration logic to coordinate agents around them. We argue the second is no longer necessary. Modern coding agents remove the need for a hand-built, domain-specific orchestration layer by providing planning, tool selection, error recovery, and session management natively. However, they do not supply the domain-specific knowledge—both the scientific context and the task-specific capabilities a problem requires. We present Portable Units of Knowledge (PUKs) to bridge this gap: a framework-agnostic, directly invocable packaging of the knowledge an agent needs to carry out a scientific task. We argue that building PUKs, rather than the orchestration around them, is where development effort should now be focused and demonstrate this in two parts. First, we extract PUKs from four existing multi-agent scientific systems—three in atomistic simulation, one in autonomous synchrotron-beamline operation—and expose them directly to a single coding agent; without the original orchestration, reproduced experiments match the originals. Second, we investigate how much human supervision is needed to construct PUKs from scratch. Using a molecular-dynamics study as a test case, we have a coding agent build PUKs under progressively less supervision and use them to reproduce a target simulation. We report the tradeoffs between human effort, fidelity of constructed PUKs to the reference procedure, and quality of the reproduced results. More broadly, our results suggest that coding agents can help capture scientific knowledge from existing research materials with limited human supervision, and that packaging this knowledge as PUKs enables its reuse across different agent systems.

\end{abstract}



\section{Introduction}
\label{sec:related-work}


For multi-agent and multi-LLM systems in science, a substantial share of the system often consists not of scientific logic but of coordination code: group-chat managers, speaker-selection rules, supervisor agents, shared blackboards, and routing schemas that determine which agent acts next and how results move between them. This coordination layer exists to solve a specific problem: getting several narrow, single-purpose agents to act as one coherent system. To construct this layer researchers hand-orchestrate the system, designing bespoke connections, control flows, and pipelines that specify how agents interact. Alternatively, they may rely on orchestration frameworks such as AutoGen or LangGraph, which reduce the need to implement orchestration primitives from scratch, but introduce their own abstractions, configuration requirements, and complexities. In either case, researchers must devote substantial effort to designing and maintaining this machinery that coordinates scientific capabilities.
But modern coding agents no longer need that problem solved for
them. Systems such as Claude Code \cite{anthropic2025claudecode}, Codex \cite{openai2025codexcli}, and Hermes Agent \cite{hermesagent2026}  already \new{have internalized orchestration that lets them} plan
multi-step tasks, select and sequence tools, recover from errors,
and manage long sessions natively. This raises a direct question: in a multi-agent or multi-LLM
science system, how much of
the orchestration layer is still doing necessary work, and how much
has simply become redundant? We argue that \new{the part hand-built for a specific domain} is \new{largely} redundant. \new{To be clear, we do not claim that orchestration disappears. Modern coding agents, together with their harnesses, already provide general-purpose orchestration capabilities: they dynamically determine which steps to take, in what order, and with which tools. As a result, the sequence of decisions need not be explicitly designed for each task. Therefore, we argue that domain-specific orchestration, the hand-built workflows that encode assumptions about a domain and
fix in advance the sequence of decisions needed to carry it out, can be removed. Throughout this paper, removing the orchestration layer refers specifically to removing this domain-specific orchestration.} A related pattern is also less needed now: giving each agent its own persona through a specialized system prompt --- a Scientist, a Critic, an Engineer. This was required when a model needed a narrow role spelled out to perform well. Modern models don't need this kind of prompted specialization, and one coding-agent session can hold the reasoning that used to be split across several personas. However, what remains essential, and what must still be supplied to the agent, is the scientific knowledge needed to carry out the work. This includes both \emph{domain-specific context}---the technical know-how, procedures, conventions, and publications that describe how the science should be done---and \emph{task-specific capabilities}, such as simulation routines, analysis scripts, or instrument-control functions that let the agent carry it out. We call a packaged unit of either a \emph{Portable Unit of Knowledge} (PUK). A PUK can therefore take many forms---an MCP server or tool, a skill file, a publication, a script, or another resource that a coding agent can discover and invoke directly, 
with no \new{domain-specific} orchestration layer built around it. 

We present this argument in two parts. First, we take four existing multi-agent science systems, spanning three orchestration frameworks. We strip out their
\new{hand-built} orchestration entirely, exposing only the underlying capabilities as
PUKs to a single coding agent. We use this to test \new{whether a coding agent's own orchestration can stand in for the original hand-built one}, and show that modern agents can reproduce the original experiments across all four systems, with results matching the original multi-agent outputs. Second, we ask the reverse question: how much human effort does it take to have a coding agent build PUKs from scratch? Using a molecular-dynamics case study, we have a coding agent construct new PUKs under decreasing degrees of human supervision, from a fully supervised, staged build to a single largely unattended pass, and report the resulting tradeoff between supervision and PUK quality. 

Several recent systems address adjacent problems. Code2MCP \cite{Ouyang2026-hd} converts GitHub repositories into MCP servers via a multi-agent pipeline. Paper2Agent \cite{Miao2025-kf} converts a paper and its codebase into an MCP-backed agent and validates that it reproduces the paper's results. Paper2Code \cite{Seo2025-lp} instead generates a full repository from a paper's description via a planning pipeline, and PaperCompiler \cite{liu2026papercompiler} extends this line by compiling paper evidence into explicit repository-level specifications rather than free-form plans, improving fidelity to the source method. Van Clief and McDermott \cite{Van-Clief2026-zb} propose replacing framework orchestration with plain files and folder structure and present the Model Workspace Protocol (MWP) for sequential, human-reviewed workflows. Separately, Hans and Bilionis \cite{Hans2026-yv} give a coding agent a tracked-claim workflow (Paper-replication) for reproducing SciML papers' computational claims from scratch, validated across twelve runs on four papers, and Kohler et al. \cite{Kohler_undated-xd} do the same for social-science results. Two concurrent systems distill reusable operational knowledge for research agents. Repo-To-Skill \cite{chen2026repo} authors new Agent Skills from repositories and papers via a dedicated distillation pipeline. Closer to our domain, a self-evolving memory framework for materials-research agents \cite{liu2026harnessing} stores facts (observations, failure warnings, boundary conditions) and skills (reusable procedures and scripts) in a persistent memory subsystem, showing gains on materials-tool-use, density functinoal theory (DFT) equation-of-state fitting, and practical VASP/LAMMPS workflows. These systems focus on constructing a tool or knowledge layer, or on generating code directly from a paper. We instead start from existing multi-agent systems that already have \new{a hand-built} orchestration layer, remove that layer, and show that the scientific capability underneath\new{, given to a general coding agent,} is sufficient to reproduce the original results.

\section{Results}
\label{sec:case-studies}

\subsection{Part I: Porting Existing Multi-Agent Systems into PUKs}
\label{sec:part1-methods}

We selected four multi-agent science systems as examples, and tested converting them into PUKs: three in atomistic
simulation and one in autonomous synchrotron-beamline operation.
They were chosen to span three orchestration frameworks and four distinct
coordination topologies: nested group chats stitched together by
proxy agents (AtomAgents \cite{Ghafarollahi2024-ti}), a single group
chat with LLM-driven speaker selection (LAMMPS-Agents
\cite{Vriza2026-gp}), a compiled state graph with an explicit
supervisor (DREAMS \cite{wang2026dreamsdensityfunctionaltheory}), and a deterministic,
hand-wired pipeline of classifier-routed cognitive blocks (VISION
\cite{Mathur2025-dp}). For each system, we identify the scientific
capabilities and domain knowledge in the original implementation, package them
as PUKs, and remove the agent roles and orchestration logic around them. Once
built, these PUKs are connected directly to Claude Code. We then ask Claude
Code to reproduce an experiment from the original system using a single
natural-language prompt. Claude Code carries out the experiment on its own,
deciding when and how to use the available PUKs, with no intermediate human
intervention or separate orchestration layer. Unless stated otherwise, experiments in this paper were run with Claude Code (versions 2.1.114 to 2.1.337), using Claude Opus 4.7, 4.8, and 5.5.

For each of the four case studies below, we describe the system's original orchestration logic, what remains after the port, and one representative experiment reproduced through the port; in this part of the study, MCP is the form factor used to package PUKs. The number of servers per port is a packaging choice that follows the structure of each original codebase; it plays no orchestration role, since the coding agent sees a single set of tools however they are grouped. Splitting tools across servers does keep them modular: a server can be shared or reused on its own. Additional reproduced experiments are given in Appendix~\ref{sec:appendix-experiments}. Full agent rosters and exhaustive stripped-component listings are provided in Appendix~\ref{sec:appendix-rosters} for readers who want to verify the mapping line by line. Table~\ref{tab:cross-system-summary} provides a summary of the porting transformation across all four systems. \new{Because PUKs are meant to be portable, we also tested whether they depend on the coding agent that runs them. We reran the four experiments in this section with Codex~\cite{openai2025codexcli}, using the same MCP servers and prompts. All four reproduced the original results, with only small differences from the Claude Code runs. Full details are given in Appendix~\ref{sec:appendix-codex}.}




\begin{table}[htbp]
\centering
\caption{Summary of the porting transformation. $^\dagger$LAMMPS-Agents' original tool count (47) is not stated in the paper; it is a code-verified figure of the public implementation (ANL-NST/LAMMPS-Agents).}
\label{tab:cross-system-summary}
\small
\setlength{\tabcolsep}{4pt}
\renewcommand{\arraystretch}{1.1}
\begin{tabularx}{\textwidth}{@{}>{\raggedright\arraybackslash}p{0.16\textwidth}
                                >{\raggedright\arraybackslash}p{0.14\textwidth}
                                >{\raggedright\arraybackslash}p{0.20\textwidth}
                                >{\centering\arraybackslash}p{0.10\textwidth}
                                >{\centering\arraybackslash}p{0.10\textwidth}
                                >{\centering\arraybackslash}p{0.12\textwidth}@{}}
\toprule
\textbf{System} & \textbf{Framework} & \textbf{Coordination mechanism} & \textbf{Agents} & \textbf{Tools before} & \textbf{Tools after} \\
\midrule
AtomAgents      & AutoGen   & Nested group chats via proxy-driven \texttt{initiate\_chat} chains & 14 & 22 & 12 \\
LAMMPS-Agents   & AutoGen   & Single group chat, dynamic (AG2) speaker selection & 11 & 47$^\dagger$ & 31 \\
DREAMS          & LangGraph & Compiled state graph, explicit Supervisor node & 4 & 21 & 20 \\

VISION          & Custom (cogs) &Classifier routing + Deterministic cog workflows  & 6 & 37 & 37 \\
\bottomrule
\end{tabularx}
\end{table}

\subsubsection{Case Study 1: AtomAgents}
\label{sec:atomagents}

\paragraph{Original Orchestration Logic}
\label{sec:atomagents-orchestration}

AtomAgents~\cite{Ghafarollahi2024-ti} is a physics-aware multi-agent
platform for autonomous alloy design and discovery, covering the
multi-scale materials pipeline: lattice and elastic constants,
surface and stacking-fault energies, screw-dislocation construction
and Peierls-barrier estimation via the nudged elastic band (NEB) method, and fracture toughness for
unary and binary face-centred cubic (FCC) and body-centred cubic (BCC) systems. Simulations run through LAMMPS
with embedded-atom method (EAM), modified embedded-atom method (MEAM), and moment tensor potentials (MPT). The system is
built on \textbf{AutoGen}~\cite{wu2024autogen}.

AtomAgents defines fourteen agent instances across five AutoGen
agent classes (full roster in Appendix~\ref{sec:appendix-atomagents},
Table~\ref{tab:atomagents-agents}). The paper profiles nine of these with individual
system-message personas: \emph{Scientist}, \emph{Assistant}, \emph{Engineer}, \emph{Coder},
\emph{Planner}, \emph{Critic}, \emph{Plot\_analyzer}, and \emph{Assistant\_knowledge\_retrieval}
and \emph{Reviewer\_knowledge\_retrieval} (the two
retrieval-augmented agents backed by a ChromaDB literature corpus).
The remaining five are \texttt{UserProxyAgent} variants whose job is
to initiate and relay between chats. AtomAgents composes multiple \texttt{GroupChat}
instances, each with its own manager, linked by roughly ten
\texttt{initiate\_chat} invocations per run, each spawning its own
bounded conversation. State moves between these nested chats through
intermediate files on disk (LAMMPS inputs, potential configs, CSV
logs, plots) and, within a chat, through the AutoGen message stream.
Twenty-two functions are registered against agents via
\texttt{register\_for\_llm}: eleven wrap LAMMPS-driven simulations
directly, invoked only by the Engineer agent, and eleven more exist
purely to spawn sub-chats, delegate to the Plot\_analyzer or Coder
agents, or bridge into the retrieval-augmented generation (RAG) chat. The LAMMPS commands each
simulation function executes are hand-written directly in the Python
source rather than generated by an LLM at runtime. Model assignment
across the system is as follows: GPT-4o drives nearly every
agent, including the vision-capable \emph{Plot\_analyzer} and
the retrieval-augmented \emph{Assistant\_knowledge\_retrieval}/\emph{Reviewer\_knowledge\_retrieval}
pair, while GPT-4-turbo is used for \emph{Planner} and
\emph{Critic}; a separate embedding model indexes the RAG
literature corpus. With this multi-agent architecture, AtomAgents demonstrates a broad range of materials workflows, including literature-informed property calculations, dislocation analysis, fracture-toughness prediction, and hypothesis generation and validation through atomistic simulations.

\paragraph{Replacing Orchestration with MCP Tools}
\label{sec:atomagents-mcp-port}

The port is a single MCP server
(\texttt{atomagents-simulations}) exposing twelve tools across eight
modules --- setup, lattice, elastic, surface, stacking-fault,
dislocation, fracture, and utility functions.  The fourteen agents, the nested \texttt{GroupChat}/\texttt{initiate\_chat} structure, and the different model tiers are all removed: task
decomposition, image interpretation, and code authoring are
performed natively by the single coding agent in one context. The ChromaDB retrieval layer is not carried over, since modern coding agents
do not need dedicated retrieval infrastructure of this kind. Therefore the vector
database, embedding search, and the two RAG agents that queried it are removed. We do note that papers,
documentation, datasets, and similar sources still count as PUKs, 
since they provide the grounding a task may need. They simply no longer
require a retrieval pipeline built around them, as the coding agent can read
them directly from the workspace or retrieve them from the web when needed.
The experiment reproduced here required no literature grounding, so no
grounding documents were provided. Every
scientific capability the paper's evaluation exercises --- lattice
and elastic constants for Al, Ni, and W; fracture toughness across
the full NbMo concentration series --- is preserved. Table~\ref{tab:atomagents-tool-agent} maps the twelve surviving MCP
tools to the agent that held each capability in the original. Two
things are visible once the mapping is made explicit. First, the
split between execution and reasoning was already latent in the
original source: every simulation tool was registered only to the
\emph{Engineer} agent, while every wrapper or delegation function was
registered against the reasoning agents. Second, eleven of the twenty-two registered functions were stripped in the port (Appendix~\ref{sec:appendix-atomagents}, Table~\ref{tab:atomagents-stripped}) showing that roughly half of AtomAgents tool capability was actually just routing between agent roles.

\begin{table}[htbp]
\centering
\caption{AtomAgents: MCP tools and the corresponding agents that held each capability in the original AutoGen implementation, per Ghafarollahi and Buehler~\cite{Ghafarollahi2024-ti}. Where multiple agents appear, the original registered the function against all of them via chained \texttt{register\_for\_llm} calls.}
\label{tab:atomagents-tool-agent}
\small
\setlength{\tabcolsep}{3.5pt}
\renewcommand{\arraystretch}{1.10}
\begin{tabularx}{\textwidth}{@{}
    >{\raggedright\arraybackslash}p{0.38\textwidth}
    >{\raggedright\arraybackslash}p{0.16\textwidth}
    >{\raggedright\arraybackslash}X@{}}
\toprule
\textbf{MCP tool} & \textbf{MCP module} & \textbf{Original agent(s)} \\
\midrule
\texttt{create\_working\_folder}     & setup    & Engineer \\
\texttt{create\_potential\_file}     & setup    & Engineer \\
\texttt{create\_crystal}             & setup    & Engineer \\
\midrule
\texttt{suggest\_orientation}        & utilities & Engineer \\
\texttt{list\_potentials}            & utilities & (new; no counterpart) \\
\midrule
\texttt{lattice\_constant\_simulation}  & lattice   & Engineer \\
\texttt{elastic\_constant\_simulation}  & elastic   & Engineer \\
\texttt{surface\_energy\_simulation}    & surface   & Engineer \\
\texttt{stacking\_fault\_simulation}    & stacking\_fault & Engineer \\
\midrule
\texttt{create\_screw\_dislocation}  & dislocation & Engineer \\
\texttt{neb\_screw\_simulation}      & dislocation & Engineer \\
\midrule
\texttt{critical\_stress\_intensity} & fracture  & Assistant, Critic, Scientist, Planner \\
\midrule
\multicolumn{2}{r}{\textbf{Total tools}} & \textbf{12} \\
\bottomrule
\end{tabularx}
\end{table}

\paragraph{Reproduced Experiment: Screw Dislocation in Tungsten}
\label{sec:exp-atomagents-screw}

\begin{quote}
\itshape
\textbf{Prompt:} ``Compare the structure of
$\frac{1}{2}\langle111\rangle$ screw dislocation in W using
\texttt{W\_Zhou04.eam.alloy} and \texttt{w\_eam4.fs} EAM potentials.
The dislocation line is aligned along $[\bar{1}11]$ direction, and
dislocation glide and glide plane normal directions are
$[1\bar{1}2]$ and $[110]$, respectively.''
\end{quote}



This task corresponds to Experiment~II (Fig.~4) of ~\cite{Ghafarollahi2024-ti}, which compares the two potentials by
the screw-core structure shown in their differential-displacement (DD)
maps: \texttt{W\_Zhou04.eam.alloy} gives a polarized (non-compact) core
and \texttt{w\_eam4.fs} gives a compact (unpolarized) core.

For each potential the coding agent runs \path{create_potential_file} and
\path{lattice_constant_simulation} to obtain the BCC~W lattice
constant, followed by \path{create_screw_dislocation}, which builds a
supercell aligned to the specified directions ($[\bar{1}11]$ line,
$[1\bar{1}2]$ glide, $[110]$ glide-plane normal), introduces a
$\frac{1}{2}\langle111\rangle$ screw dislocation, relaxes it, and renders the DD map. Tools are selected and
sequenced directly from their docstrings.

\begin{figure}[htbp]
\centering
\begin{minipage}[t]{0.48\textwidth}
\centering
\includegraphics[width=\linewidth]{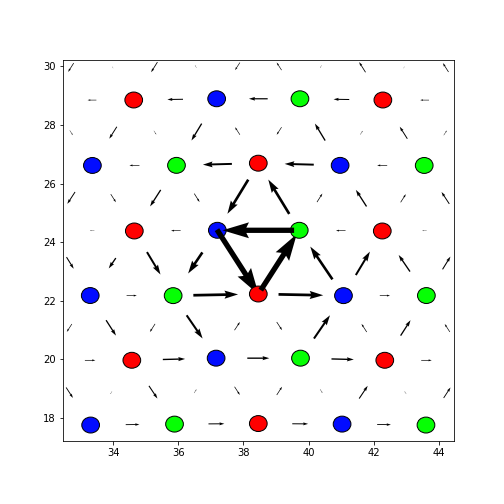}
\vspace{2pt}
\subcaption{Original, \texttt{w\_eam4.fs}.}
\label{fig:exp2-dd-orig-eam4}
\end{minipage}\hfill
\begin{minipage}[t]{0.48\textwidth}
\centering
\includegraphics[width=\linewidth]{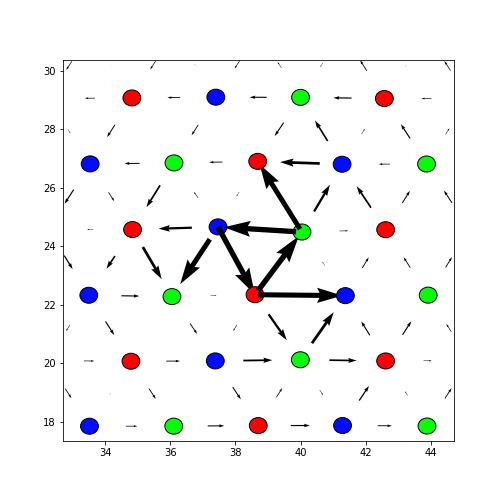}
\vspace{2pt}
\subcaption{Original, \texttt{W\_Zhou04.eam.alloy}.}
\label{fig:exp2-dd-orig-zhou04}
\end{minipage}

\vspace{6pt}

\begin{minipage}[t]{0.48\textwidth}
\centering
\includegraphics[width=\linewidth]{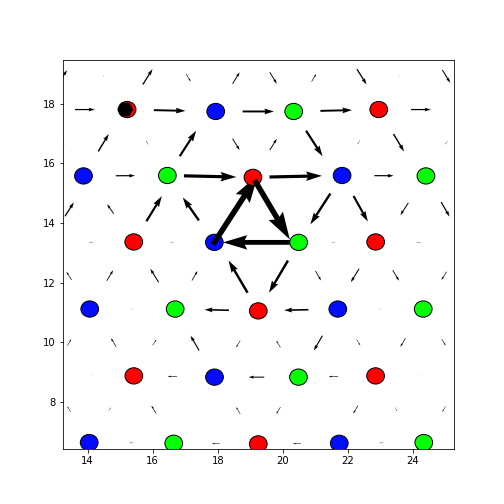}
\vspace{2pt}
\subcaption{MCP port, \texttt{w\_eam4.fs}.}
\label{fig:exp2-dd-mcp-eam4}
\end{minipage}\hfill
\begin{minipage}[t]{0.48\textwidth}
\centering
\includegraphics[width=\linewidth]{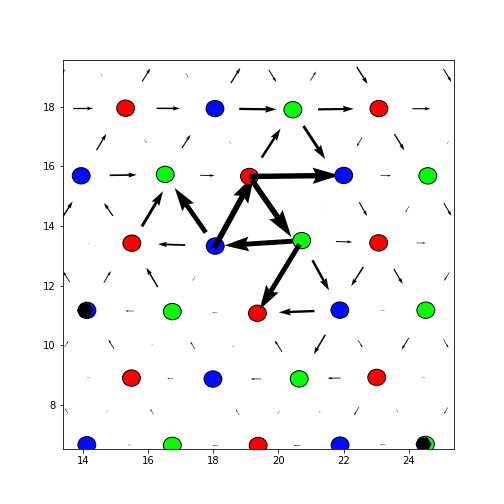}
\vspace{2pt}
\subcaption{MCP port, \texttt{W\_Zhou04.eam.alloy}.}
\label{fig:exp2-dd-mcp-zhou04}
\end{minipage}

\caption{Differential-displacement maps of the
$\frac{1}{2}\langle111\rangle$ screw dislocation in W. Top row: original
AutoGen system (Fig.~4 of Ghafarollahi and
Buehler~\cite{Ghafarollahi2024-ti}). Bottom row: MCP port. Left column
\texttt{w\_eam4.fs} (compact/unpolarized core); right column
\texttt{W\_Zhou04.eam.alloy} (polarized/non-compact core). The port
gives the same core classification as the original for both potentials.}
\label{fig:exp2-dd-plots}
\end{figure}

Figure~\ref{fig:exp2-dd-plots} shows the DD maps produced by the port.
For \texttt{w\_eam4.fs} the screw displacement is distributed
symmetrically about a single core site (compact core); for
\texttt{W\_Zhou04.eam.alloy} it is spread asymmetrically across
neighbouring sites (polarized core). This matches the classification
reported in the original paper. In the original AutoGen system the DD-map analysis was done by a separate vision agent (the \emph{Plot\_analyzer}) called through a dedicated tool; in the port the coding agent ingests the DD maps directly as part of its native multimodal input, with no separate vision model or tool call involved. General-purpose coding-agent vision has improved rapidly over the past year and is no longer a meaningfully separate capability from the rest of the model~\cite{li2025survey}.


\subsubsection{Case Study 2: LAMMPS-Agents}
\label{sec:lammps-agents}

\paragraph{Original Orchestration Logic}
\label{sec:lammps-orchestration}

LAMMPS-Agents~\cite{Vriza2026-gp} is a multi-agent system for
autonomous classical molecular-dynamics workflows built on
\textbf{AutoGen}~\cite{wu2024autogen} (the AG2 framework), covering
lattice-constant and cohesive-energy calculation, elastic-tensor
calculation, phonon dispersion via Phonopy, and melting-point
    determination through interface coexistence. The paper describes
eleven agent roles (full roster in Appendix~\ref{sec:appendix-lammps}, Table~\ref{tab:lammps-agents}).


Coordination builds on AutoGen's dynamic agent selection and
human-in-the-loop feedback, with each agent given a narrow,
expert-level role through its own system prompt, and a function
registry that maps specialized tool functions to the appropriate
agent. Two mechanisms in the paper handle workflow gating and error
recovery. Before generating a LAMMPS input file, the LAMMPS input
agent checks workflow status for the existence of a valid potential
and a valid structure file, proceeding only if that check passes.
The LAMMPS input reviewer agent separately monitors simulation logs
for known failure signatures --- invalid or deprecated commands,
numerical instabilities such as atom loss or box deformation, and
missing potential files or incorrect atom types --- and collaborates
with the relevant task agent to regenerate or fix the input,
repeating until the simulation executes without error; a human can
also intervene through the administrator agent at this point.
Simulations run on the Carbon HPC cluster at the Center for Nanoscale
Materials at Argonne National Laboratory (\url{https://wiki.anl.gov/cnm/HPC/Network_Access}), with the HPC agent packaging simulation files, uploading
them via secure copy protocol under a TORQUE-based job scheduler,
submitting jobs, and downloading results, or alternatively on a
local LAMMPS installation. The paper specifies the underlying model only for the vision
component: the melting-point simulations are inspected by two vision
models, both GPT o3, which decide at each step whether a
roughly 50:50 solid--liquid interface has formed and whether the
structure has fully melted. The models behind the
remaining agents are not stated in the paper; in the public
implementation (ANL-NST/LAMMPS-Agents), GPT-4o drives nearly every
agent --- the structure, potential, elastic-constants, input-reviewer,
HPC, results-analysis, and phonopy agents, together with the
administrator and the group-chat manager that performs speaker
selection --- while o3 is used for the LAMMPS input agent and GPT-4.1
for the web scraper agent. The developed architecture successfully automates both static and dynamic atomistic simulations, including lattice and cohesive properties, elastic constants, phonon dispersion, and melting-point estimation, with results closely matching those obtained by human experts.

\paragraph{Replacing Orchestration with MCP Tools}
  \label{sec:lammps-mcp-port}

  The port distributes domain capability across seven MCP servers ---
  structure, potential, LAMMPS-input, LAMMPS-executor, results,
  visualization, and Phonopy --- exposing thirty-one tools
  (Table~\ref{tab:lammps-tool-agent}) in place of the forty-seven
  functions the original registered across its agents. Most of that
  reduction comes from removing functions that were not scientific
  capabilities: generic file-I/O helpers, search-and-fallback routines for locating potential files,
  and the input agent's workflow-status checks are all dropped, since
  the coding agent supplies them natively
  (Appendix~\ref{sec:appendix-lammps},
  Table~\ref{tab:lammps-stripped}). One group is consolidated instead:
  the original's six Phonopy functions become three tools --- set up
  displacements, run force calculations, generate the dispersion ---
  whose order was fixed by the phonopy agent's system prompt in the
  original but is now determined by the coding agent from their
  docstrings. Tool outputs are structured JSON
  rather than free-form strings, removing the
  interpretation burden that partly motivated the original's reviewer
  role. All servers share a workspace
  directory, so a single session composes tools across them without
  external coordination. The group chat, its speaker-selection
  mechanism, the eleven agents and their system prompts, the reviewer
  agent's log-monitoring loop, and the two vision models that inspected
  the melting simulations are removed; the coding agent plans,
  sequences, recovers from errors, and reads rendered frames directly.
  LAMMPS runs locally as a subprocess rather than through job submission
  to a scheduler. 


\begin{table}[htbp]
\centering
\caption{LAMMPS-Agents: MCP tools and the corresponding agent role described in the original paper as responsible for each capability. Source: Tables 1 and 2 of Vriza et al.~\cite{Vriza2026-gp}.}
\label{tab:lammps-tool-agent}
\footnotesize
\setlength{\tabcolsep}{3.5pt}
\renewcommand{\arraystretch}{1.25}
\begin{tabularx}{\textwidth}{@{}
    >{\raggedright\arraybackslash}p{0.42\textwidth}
    >{\raggedright\arraybackslash}p{0.20\textwidth}
    >{\raggedright\arraybackslash}X@{}}
\toprule
\textbf{MCP tool} & \textbf{MCP server} & \textbf{Original agent role} \\
\midrule
\texttt{create\_crystal}, \texttt{create\_alloy}, \texttt{list\_structure\_files} & structure-server & Structure creation agent \\
\midrule
\texttt{download\_potential}, \texttt{download\_from\_openkim}, \texttt{create\_sw\_potential}, \texttt{list\_potential\_files} & potential-server & Potential agent \\
\texttt{validate\_potential} & potential-server & Potential agent / LAMMPS input reviewer agent \\
\texttt{list\_available\_sources} & potential-server & Potential agent / Web scraper agent \\
\midrule
\texttt{generate\_lattice\_constants\_input}, \texttt{generate\_melting\_point\_input}, \texttt{list\_input\_files\_tool} & lammps-input-server & LAMMPS input agent \\
\texttt{generate\_elastic\_constants\_input} & lammps-input-server & LAMMPS input agent / Elastic constants agent \\
\midrule
\texttt{run\_lammps\_simulation}, \texttt{list\_lammps\_log\_files} & lammps-executor-server & HPC agent \\
\texttt{run\_lammps\_batch\_simulation} & lammps-executor-server & HPC agent (new; batch variant) \\
\midrule
\texttt{parse\_lammps\_log}, \texttt{extract\_lattice\_constants}, \texttt{list\_results\_files} & results-server & Results analysis agent \\
\texttt{extract\_elastic\_constants} & results-server & Results analysis agent / Elastic constants agent \\
\midrule
\texttt{setup\_phonon\_calculation\_tool}, \texttt{run\_phonon\_force\_calculations\_tool}, \texttt{generate\_phonon\_dispersion\_tool}, \texttt{list\_phonon\_files\_tool} & phonopy-server & Phonopy agent \\
\midrule
\texttt{render\_dump\_frame}, \texttt{render\_multiple\_frames}, \texttt{create\_dump\_animation}, \texttt{analyze\_dump\_file}, \texttt{list\_visualization\_files} & visualization-server & Results analysis agent \\
\texttt{plot\_melting\_analysis} & visualization-server & Results analysis agent / Melting point calculation agent \\
\texttt{plot\_elastic\_constants} & visualization-server & Results analysis agent / Elastic constants agent \\
\midrule
\multicolumn{2}{r}{\textbf{Total tools}} & \textbf{31} \\
\bottomrule
\end{tabularx}
\end{table}

\paragraph{Reproduced Experiment: Melting Point of FCC Ni--Cu Alloy}
\label{sec:exp-lammps-melting}

\begin{quote}
    \itshape
    \textbf{Prompt:} ``Calculate the melting point of FCC nickel-copper (Ni-Cu) alloy using LAMMPS molecular dynamics. Use the solid-liquid coexistence (interface) method: first build and relax the FCC crystal, then create a solid-liquid interface by freezing the top half and melting the bottom half at high temperature in NVT, and finally run a heating simulation that ramps the temperature from room temperature past the expected melting point. Plot potential energy and heat capacity versus temperature, and identify the melting point as the heat-capacity peak.''
\end{quote}

The original system's user prompt was ``Perform a melting point simulation for a
nickel--copper alloy using LAMMPS''; the coexistence protocol was specified in its LAMMPS-input
agent's system prompt (Supplementary Fig.~S14 of~\cite{Vriza2026-gp}). Since the port has no
per-agent system prompts, the user prompt instead gives a brief summary of the protocol's three
stages; the detailed instructions of the original system prompt (specific commands, temperatures,
run lengths, and checks) are not provided.


This task corresponds to Section~2.2.4 and Supplementary Fig.~22 of ~\cite{Vriza2026-gp}, which determines the melting point
of an FCC Ni--Cu alloy through the solid--liquid coexistence
(interface) method. Melting
point is a dynamical quantity extracted from a multi-stage
molecular-dynamics workflow rather than a single deterministic
calculation, and it is read off as the peak of the heat-capacity
curve. The coding agent translates the prompt's description into concrete simulations and tool
calls. It generates the alloy through the
\texttt{structure-server} (\texttt{create\_alloy}) and writes the three LAMMPS input scripts
itself. The prompt does not say how to implement the stages; the agent chooses an
equiatomic composition, relaxes the crystal by minimization and equilibration at constant pressure and temperature (NPT), freezes the
top half with \texttt{fix setforce 0.0 0.0 0.0} (excluding that group from time integration),
melts the bottom half at $3000$~K at constant volume and temperature (NVT) --- the same temperature prescribed in the original agent's
instructions---and ramps the whole system under NPT from room temperature to 2100~K, logging
temperature and potential energy every 100 steps for the heat-capacity analysis. It executes the scripts in order through the
\texttt{lammps-executor-server} and derives the melting point through the
\texttt{visualization-server} (\texttt{plot\_melting\_analysis}), which bins the trajectory,
computes the heat capacity from the potential-energy--temperature slope, and identifies the
melting point as its peak.

 Table~\ref{tab:exp-nicu-results} reports the melting point extracted
  from the heat-capacity peak. The ported pipeline places the transition
  at $1813$~K, in agreement with the $1814$~K reported by the original
  agentic system (Supplementary Table~5 of Vriza et
  al.~\cite{Vriza2026-gp}) and within $0.9\%$ of the human-expert
  reference value of $1830$~K. The port used a different potential ---
  the elemental \texttt{Ni\_u3.eam} and \texttt{Cu\_u3.eam} funcfl files
  already present in the workspace, with LAMMPS mixing the cross-species
  term, in place of the original's fitted Cu--Ni \texttt{setfl} potential. The reproduction
  claim is therefore about the workflow rather than the exact value: the
  coding agent, driven only by the prompt and the tool docstrings,
  carries out the three-stage coexistence protocol and recovers a
  melting point consistent with both references.

\begin{table}[htbp]
\centering
\caption{Melting point of the FCC Ni--Cu alloy,
identified as the heat-capacity peak of the coexistence-interface
heating ramp. Original agent and human-expert values are from
~\cite{Vriza2026-gp}. The
melting point is an upper bound sensitive to heating rate, system
size, and potential, so the comparison is reported as a percentage
deviation rather than an exact match.}
\label{tab:exp-nicu-results}
\small
\setlength{\tabcolsep}{4pt}
\renewcommand{\arraystretch}{1.08}
\begin{tabularx}{\textwidth}{@{}>{\raggedright\arraybackslash}p{0.34\textwidth}
                                >{\raggedright\arraybackslash}X
                                >{\raggedright\arraybackslash}X
                                >{\raggedright\arraybackslash}X@{}}
\toprule
\textbf{Quantity} & \textbf{Agent (SI Table~5)} & \textbf{Human expert} & \textbf{MCP port} \\
\midrule
Melting point $T_m$ (heat-capacity peak) & 1814 K & 1830 K & 1813 K \\
Deviation vs.\ human expert              & $-0.87\%$ & --- & $-0.93\%$ \\
\bottomrule
\end{tabularx}
\end{table}

\begin{figure}[htbp]
\centering

\includegraphics[width=0.8\textwidth]{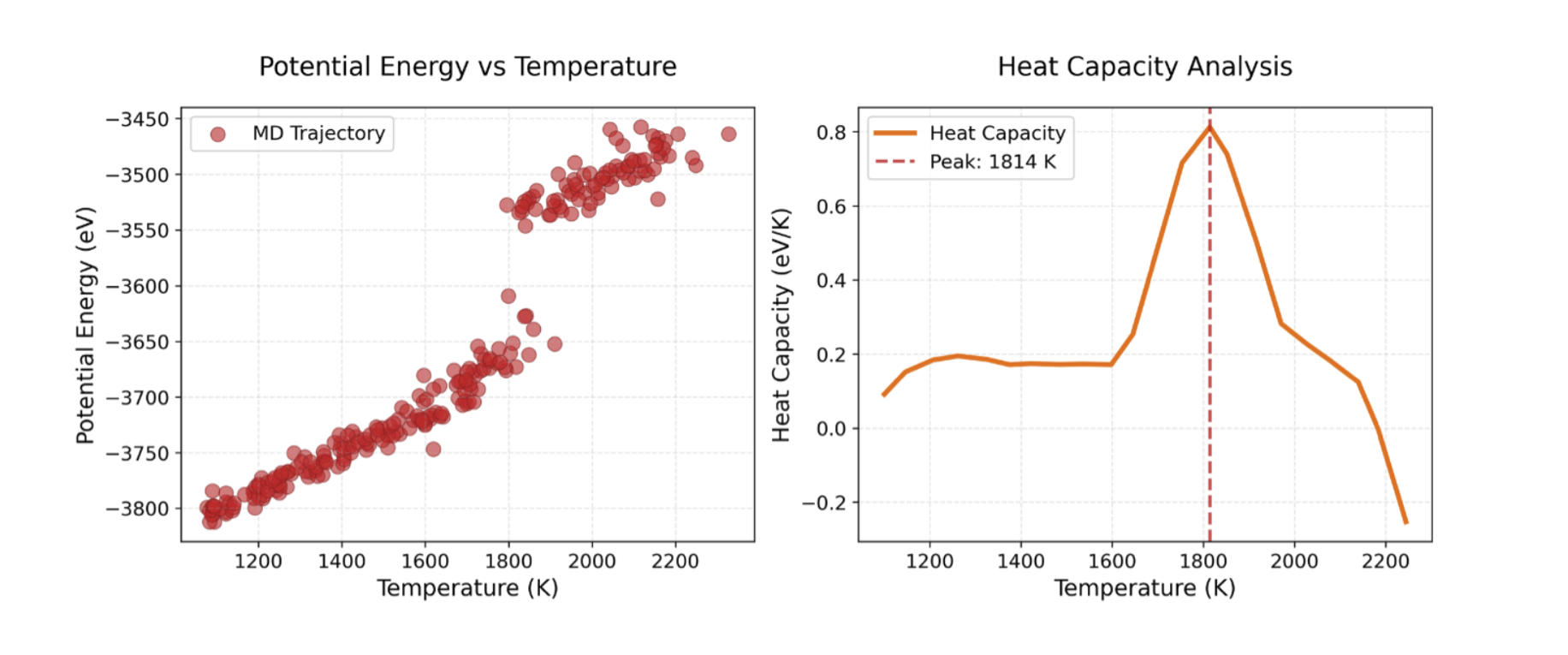}
\caption*{(a) Original LAMMPS-Agents result, reproduced from Supplementary Fig.~22 of Vriza et al.~\cite{Vriza2026-gp}.}

\vspace{0.8em}

\includegraphics[width=0.8\textwidth]{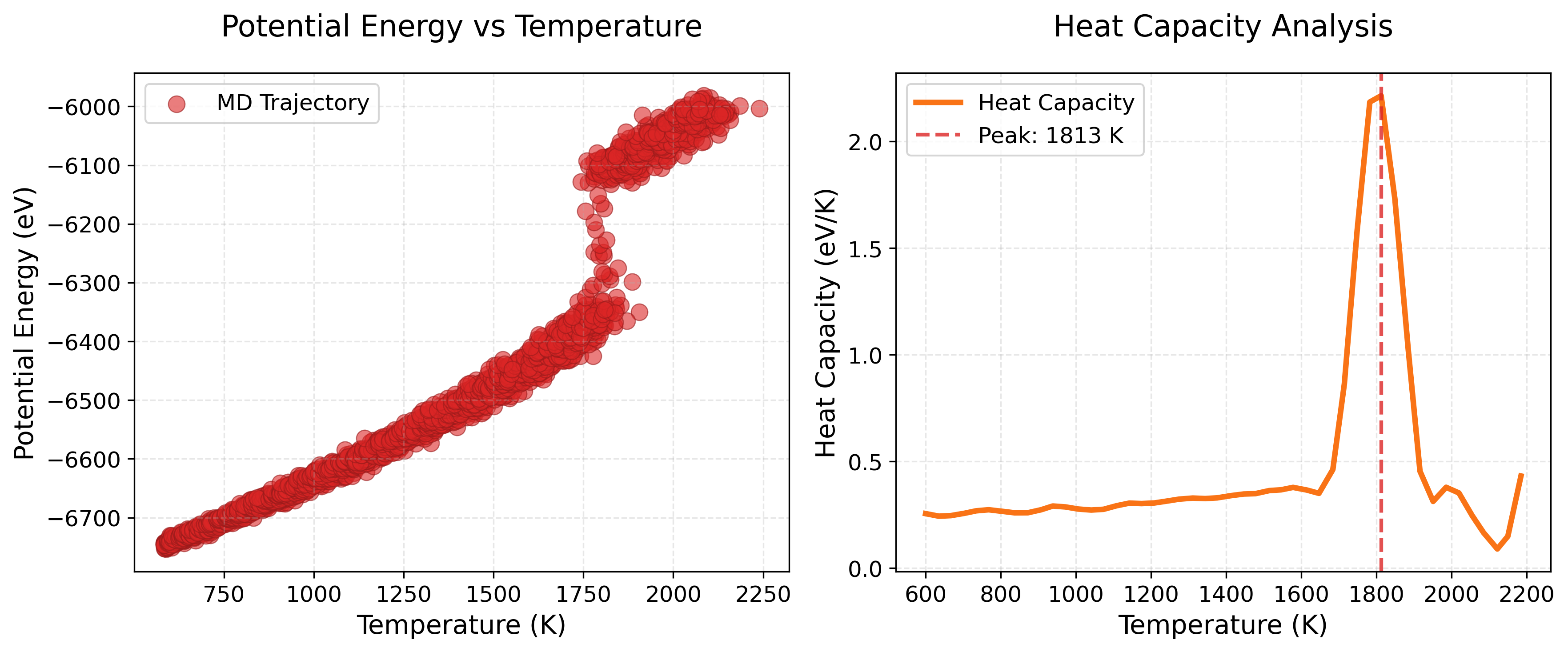}
\caption*{(b) MCP port.}

\caption{Melting-point analysis for the FCC Ni--Cu
alloy. The original LAMMPS-Agents system (top) and the MCP port
(bottom) both show the potential energy versus temperature together
with the derived heat-capacity curve. The heat-capacity peak marks the
melting point, with the port placing the transition at $1813$~K
compared to the original's $1814$~K.}
\label{fig:exp-nicu-comparison}
\end{figure}

Figure~\ref{fig:exp-nicu-comparison} shows the melting analysis
produced by the two systems. Each plot pairs the potential
energy--temperature trajectory (left) with the derived heat-capacity
curve (right), whose peak marks the melting point. In both, the
potential energy climbs smoothly through the solid regime, jumps
across the melting transition as the latent heat is absorbed, and
continues through the liquid regime, while the heat capacity shows a
single sharp peak at the transition. The port's peak at $1813$~K
agrees with the $1814$~K peak of the original agentic run.

\subsubsection{Case Study 3: DREAMS}
\label{sec:dreams}

\paragraph{Original Orchestration Logic}

DREAMS~\cite{wang2026dreamsdensityfunctionaltheory} is a multi-agent system for autonomous DFT workflows built on
  \textbf{LangGraph}~\cite{langgraph2024}, covering lattice-constant
  calculation, adsorption energy on metal surfaces, and Bayesian error estimation functional (BEEF) ensemble
  uncertainty analysis. All DFT calculations run through Quantum
  ESPRESSO (QE). The system comprises four agents: a \emph{Supervisor}, a \emph{DFT
  Agent}, and an \emph{HPC Agent} wired explicitly into the graph,
  together with a \emph{Convergence Agent} that the paper describes as a
  child agent of the DFT Agent (full roster in
  Appendix~\ref{sec:appendix-dreams}, Table~\ref{tab:dreams-agents}). Where the AutoGen systems
  above coordinate through a shared message stream, DREAMS is a compiled
  \emph{state graph}: each graph agent is a distinct LLM invocation wired
  together by explicit graph edges, with every worker returning
  unconditionally to the Supervisor and a conditional edge from the
  Supervisor routing to a worker or terminating on a \texttt{FINISH}
  signal.

  The Supervisor operates on a dictionary with five fields ---
  \texttt{input}, \texttt{plan}, \texttt{past\_steps}, \texttt{response},
  and \texttt{next} --- and on each turn produces a structured
  plan-or-response decision that either issues the next step and names the
  worker to act, or terminates and returns the final answer. Each worker is a ReAct-style
  tool-calling loop with its own tool-visibility partition. The two workers
  coordinate only through a shared CANVAS --- a shared information dashboard
  that maintains key information accessible to the agents. The fourth agent,
  the \emph{Convergence Agent}, is the LLM embedded inside the DFT Agent's \texttt{get\_convergence\_suggestions} tool: the paper describes it as a
  dedicated convergence-error-handling agent that reads a failed job's
  Quantum ESPRESSO input, output, and log files and suggests parameter
  fixes. The paper's
  Supporting Information documents twenty-one tools in total. All
 four agents are driven by Claude 3.7 Sonnet as per the implementation. Through its hierarchical multi-agent architecture, DREAMS achieves below 1\% average error relative to human experts on the Sol27LC benchmark and successfully tackles the more complex CO/Pt(111) adsorption problem, including autonomous recovery from DFT convergence failures.

\paragraph{Replacing Orchestration with MCP Tools}
\label{sec:dreams-mcp-port}

The scientific capabilities are reimplemented across two MCP servers: a
  DFT server (seventeen tools) and an HPC server (three tools). Together
  they cover every tool the original agents used for the paper's results.
  Three near-duplicate variants (single-job vs.\ batch submission, single-
  vs.\ batch-file readers) are merged into one tool each, and one unused
  subsystem (LAMMPS scripting) is dropped. The capabilities the paper
  evaluates --- Sol27LC lattice constants, CO/Pt(111) adsorption energy,
  and BEEF ensemble uncertainty --- are all preserved.

  The port removes the state graph, the Supervisor, the two worker ReAct
  loops.
  It also removes the CANVAS, the shared key--value store the original used
  for coordination. The CANVAS did two things: it was the only way the
  separate agents could pass information to one another, and it let tools
  refer to earlier results by their index in a shared list. With a single
  coding agent, neither is needed --- information stays in the agent's
  context, and tools take filenames directly. Structured state that is still needed,
  such as the mapping from each convergence-test job to its
  \texttt{(kspacing, ecutwfc)} values, is written to a JSON file on disk.
  The Convergence Agent is replaced by a plain function
  that returns the QE input, output, and log files; the coding agent reads
  them and decides what to change. One new tool is added,
  \texttt{run\_jobs\_locally}, which runs QE jobs as local subprocesses
  without a SLURM scheduler.

  In the original, each agent could call only the tools bound to it. In the port, all twenty tools are available
  to the one coding agent.
  Table~\ref{tab:dreams-port-tool-agent} lists the twenty tools by server
  and by the agent that held each one. Of the original set of tools, only CANVAS
  tools were for coordination; the rest were already scientific. The
  reduction in DREAMS therefore came from removing the graph, the
  Supervisor, and the CANVAS, not from removing tools --- unlike
  AtomAgents, where about half the tools existed to route work between
  agents.

\begin{table}[htbp]
\centering
\caption{DREAMS: MCP tools and the corresponding agents that held each capability in the original LangGraph implementation. Where a tool replaces the CANVAS's shared-state role, the original agent(s) column lists every agent that previously had CANVAS access.}
\label{tab:dreams-port-tool-agent}
\footnotesize
\setlength{\tabcolsep}{3.5pt}
\renewcommand{\arraystretch}{1.25}
\begin{tabularx}{\textwidth}{@{}
    >{\raggedright\arraybackslash}p{0.44\textwidth}
    >{\raggedright\arraybackslash}p{0.13\textwidth}
    >{\raggedright\arraybackslash}X@{}}
\toprule
\textbf{MCP tool} & \textbf{MCP server} & \textbf{Original agent(s)} \\
\midrule
\texttt{init\_structure\_data}             & dft-server & DFT\_Agent \\
\texttt{generate\_surface\_and\_get\_sites} & dft-server & DFT\_Agent \\
\texttt{generate\_adsorbate}                & dft-server & DFT\_Agent \\
\texttt{add\_adsorbate\_to\_surface}        & dft-server & DFT\_Agent \\
\texttt{find\_pseudopotential}              & dft-server & DFT\_Agent \\
\texttt{write\_qe\_script}                  & dft-server & DFT\_Agent \\
\texttt{generate\_convergence\_test}        & dft-server & DFT\_Agent \\
\texttt{generate\_eos\_test}                & dft-server & DFT\_Agent \\
\texttt{get\_kspacing\_ecutwfc}             & dft-server & DFT\_Agent \\
\texttt{read\_energy\_from\_output}         & dft-server & DFT\_Agent \\
\texttt{calculate\_lattice\_constant}       & dft-server & DFT\_Agent \\
\texttt{calculate\_formation\_energy}       & dft-server & DFT\_Agent \\
\texttt{get\_convergence\_suggestions}      & dft-server & DFT\_Agent \\
\texttt{analyze\_beef\_result}              & dft-server & DFT\_Agent \\
\midrule
\texttt{get\_files\_in\_dir}                & dft-server & DFT\_Agent, HPC\_Agent, Supervisor \\
\texttt{read\_file}                         & dft-server & DFT\_Agent, HPC\_Agent, Supervisor \\
\midrule
\texttt{run\_jobs\_locally}                 & dft-server & (new; no counterpart) \\
\midrule
\texttt{read\_file}                         & hpc-server & DFT\_Agent, HPC\_Agent, Supervisor \\
\texttt{add\_resource\_suggestion}          & hpc-server & HPC\_Agent \\
\texttt{submit\_and\_monitor\_jobs}         & hpc-server & HPC\_Agent \\
\midrule
\multicolumn{2}{r}{\textbf{Total tools}} & \textbf{20} \\
\bottomrule
\end{tabularx}
\end{table}

\paragraph{Reproduced Experiment: Lattice Constant of BCC Li}
  \label{sec:exp-dreams-bcc-li}

  \begin{quote}
    \itshape
    \textbf{Prompt:}``You are going to calculate the lattice
  constant for BCC Li through DFT. The experimental value is 3.451; use
  this to create the initial structure.''
\end{quote}


  This is the DREAMS prompt template (Problem Statement~1 of~\cite{wang2026dreamsdensityfunctionaltheory})
  instantiated for BCC Li, the system used in the DREAMS repository's demonstration, and it corresponds to the Sol27LC
  benchmark's BCC row in Table~2 of the paper. The coding agent runs the canonical
  DFT workflow end to end: it generates the BCC Li structure, locates a Perdew–Burke–Ernzerhof (PBE) pseudopotential, writes a template Quantum ESPRESSO input, generates
  a convergence-test batch (five kspacing values at the strictest
  \texttt{ecutwfc} plus five \texttt{ecutwfc} values at the strictest
  kspacing), runs, it,
  applies a 1~meV/atom accuracy threshold to select production parameters,
  generates a five-point equation-of-state scan, runs it, and fits an
  equation of state for the equilibrium lattice constant.
  The coding agent invokes the tools the workflow needs directly from
  their docstrings, with no bespoke orchestration.

\begin{figure}[htbp]
  \centering
  \includegraphics[width=0.85\textwidth]{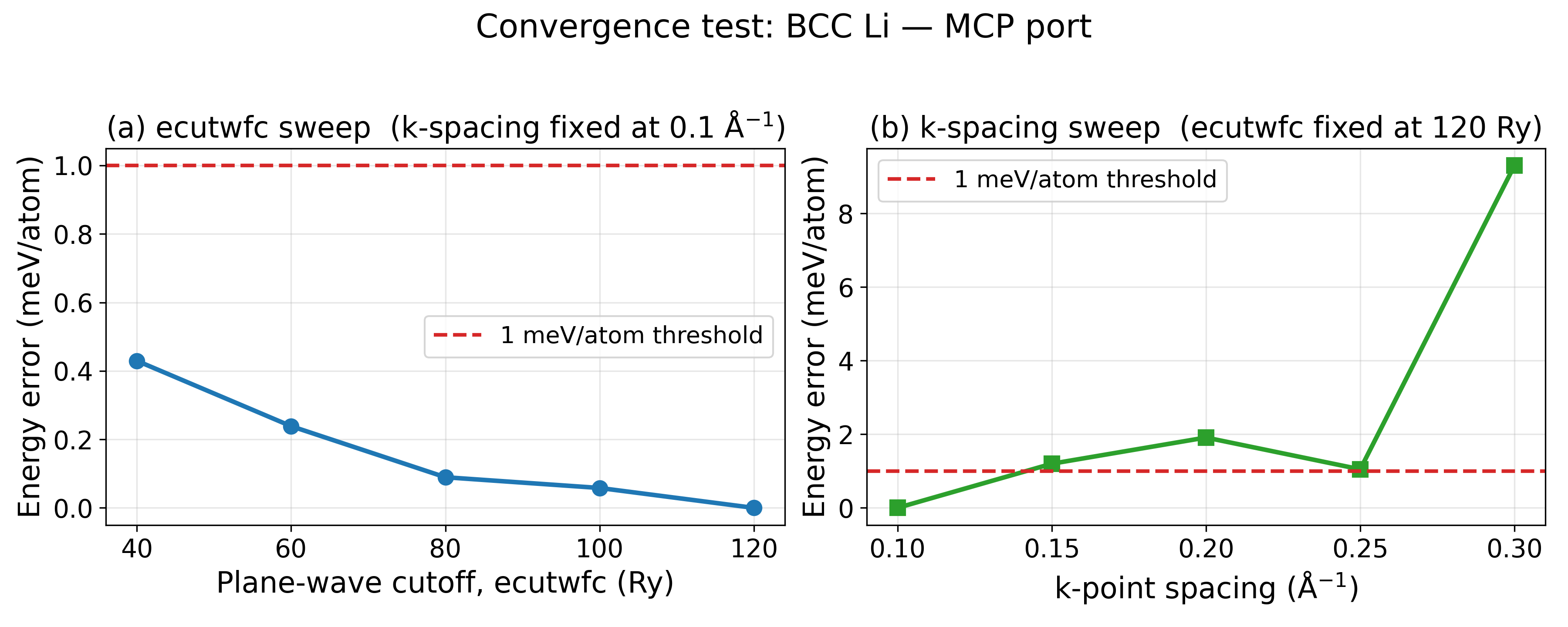}
  \caption{Convergence test for BCC Li produced by the MCP
  port. Energy error (meV/atom) is plotted against \texttt{ecutwfc} at
  fixed kspacing (left) and against kspacing at fixed \texttt{ecutwfc}
  (right); the dashed line is the 1~meV/atom accuracy threshold used to
  select production parameters. The selected \texttt{ecutwfc} $= 40$~Ry matches
  the value reported for BCC Li in Table~S1 of Wang et al.~\cite{wang2026dreamsdensityfunctionaltheory}; the selected
  kspacing of $0.1$~\AA$^{-1}$ gives a $19{\times}19{\times}19$ mesh.}
  \label{fig:exp5-convergence}
  \end{figure}

  \paragraph{Convergence test.}
  Figure~\ref{fig:exp5-convergence} shows the port's convergence-test
  results: energy error (meV/atom) against \texttt{ecutwfc} at fixed
  kspacing (left) and against kspacing at fixed \texttt{ecutwfc} (right),
  with the 1~meV/atom threshold used to choose production values. The port
  follows the same protocol as DREAMS: one batch of jobs comprising an
  \texttt{ecutwfc} sweep at fixed strict kspacing ($0.1$~\AA$^{-1}$) and a
  kspacing sweep at fixed strict \texttt{ecutwfc} ($120$~Ry), and the
  1~meV/atom threshold applied to both sweeps in one pass. The port's
  \texttt{generate\_convergence\_test} tool follows the same two-loop
  structure as the original DREAMS function of the same name, and its
  \texttt{get\_kspacing\_ecutwfc} tool carries over the paper's own
  selection routine (\texttt{select\_k\_ecut}) to apply the threshold.

  \paragraph{Selected parameters and fitted constant.}
  Table~S1 of \cite{wang2026dreamsdensityfunctionaltheory} reports, per Sol27LC system, the specific
  \texttt{ecutwfc} and k-point mesh the DREAMS system selected. For BCC Li
  that row reads \texttt{ecutwfc = 40}~Ry with a 12-point Monkhorst--Pack
  mesh; through the same selection routine, the port selects the same
  $\texttt{ecutwfc} = 40$~Ry but a finer k-point sampling (kspacing $= 0.1$~\AA$^{-1}$,
  a $19{\times}19{\times}19$ mesh for the two-atom cubic cell), because no coarser kspacing met the 1 meV / atom threshold. The port then fits $a_0 =
  3.4398$~\AA{} (Table~\ref{tab:exp5-results}) --- $0.32\%$ below the
  experimental value ($3.451$~\AA{}) and $0.11\%$ above the human-expert
  DFT reference the paper uses as ground truth ($3.4361$~\AA{}). The
  published DREAMS value ($3.44$~\AA{}, rounded in Table~S1) agrees with
  the port to two decimal places and shares the same $0.11\%$ error
  against the human-expert reference, so both land inside the sub-$1\%$
  mean absolute percentage error the paper reports for the BCC row of the
  benchmark (Table~2 of Wang et al.: $0.36\%$ averaged over 11 systems).

  \begin{table}[htbp]
  \centering
  \caption{BCC Li convergence parameters and
  lattice-constant fit. Original DREAMS values from Table~S1 of Wang et
  al.; the paper rounds $a_0$ to two decimal places. Human-expert
  reference values are the DFT calculations against which the paper
  measures its agent's error.}
  \label{tab:exp5-results}
  \small
  \setlength{\tabcolsep}{4pt}
  \renewcommand{\arraystretch}{1.08}
  \begin{tabularx}{\textwidth}{@{}>{\raggedright\arraybackslash}p{0.34\textwidth}
                                  >{\raggedright\arraybackslash}X
                                  >{\raggedright\arraybackslash}X
                                  >{\raggedright\arraybackslash}X@{}}
  \toprule
  \textbf{Quantity} & \textbf{Reference} & \textbf{DREAMS (Table~S1)} & \textbf{MCP port} \\
  \midrule
  Chosen \texttt{ecutwfc} (Ry)             & ---                 & 40             & 40 \\
  Chosen k-mesh (Monkhorst--Pack)          & ---                 & $12{\times}12{\times}12$ & $19{\times}19{\times}19$ \\
  Lattice constant $a_0$ (\AA{})           & 3.451 (experiment)  & 3.44           & 3.4398 \\
  Human-expert DFT $a_0$ (\AA{})           & 3.4361              & ---            & --- \\
  Error vs.\ human-expert DFT              & ---                 & $0.11\%$       & $0.11\%$ \\
  Error vs.\ experiment                    & ---                 & $-0.32\%$      & $-0.32\%$ \\
  \bottomrule
  \end{tabularx}
  \end{table}

\subsubsection{Case Study 4: VISION}
\label{sec:vision}

\paragraph{Original Orchestration Logic}

VISION~\cite{Mathur2025-dp} is a natural-language assistant for operating
synchrotron beamlines, deployed at the 11-BM (CMS) beamline of National Synchrotron Light Source (NSLS-II). It
differs from the three systems in that it is not built on a
general multi-agent framework such as AutoGen or LangGraph, but on a bespoke
pipeline of cognitive blocks (cogs)---individual LLMs scaffolded with
domain-specific prompts---chained in deterministic, predefined workflows.
VISION is described as an \emph{assistant} in which the sequence of cog
invocations is fixed in advance rather than chosen at run time.

VISION defines six cogs. A \emph{Transcriber} (a LoRA-fine-tuned Whisper model
that recognizes beamline-specific jargon) converts speech to text; a
\emph{Classifier} routes each request to one of five downstream capabilities; an
\emph{Operator} translates natural language into executable code for instrument control, using Bluesky \cite{allan2019bluesky}, the Python-based experiment-control framework used at the beamline; an \emph{Analyst} maps requests onto SciAnalysis protocols; a \emph{Refiner} converts a user's description of a new
function into a JSON catalog entry; and a \emph{Chatbot} answers domain questions
over a retrieval-augmented corpus. Coordination is a central \texttt{cog\_manager}
that reads an input-channel field off a MinIO message queue and dispatches to one
of three hand-wired workflows (beamline-command, add-custom-function, and
chatbot). Within the command workflow the steps run in the fixed order
Transcriber~$\rightarrow$~Classifier~$\rightarrow$~(Operator~$\mid$~Analyst~$\mid$~Note-taker~$\mid$~gpCAM~$\mid$~xiCAM).
The last three are not cogs but hooks, triggered directly by the Classifier's
label: the Note-taker saves the user's note to a log file, and the other two
trigger the existing gpCAM and xiCAM tools.
Every step is logged to a relational (SQLite) database. Model assignment is per-cog and mixed-host: local models
served through Ollama on an H100 server (e.g.\ Qwen2.5-Coder for the Operator,
Qwen2 for the Classifier) alongside cloud models (GPT-4o) for the Refiner and
Chatbot.

Two mechanisms carry the domain capability. The Operator and Analyst cogs do not
register callable tools in the AutoGen sense; instead each cog's system prompt is
built dynamically at inference from a central JSON catalog
(\texttt{command\_examples.json}) rendered through a Jinja template, so that the
beamline function signatures and few-shot examples relevant to a request are
compiled into the prompt on demand. That catalog defines the system's entire
visible capability surface: twenty-five Operator beamline functions (sample
initialization, measurement, absolute and relative motor moves, temperature
control, alignment, and safety), nine SciAnalysis analysis protocols, and three
hooks into existing beamline tools (note-taking, gpCAM, and xiCAM)---thirty-seven
distinct capabilities in total. The resulting cog-based architecture enables VISION to coordinate a diverse set of scientific capabilities for autonomous X-ray beamline operation, analysis, and domain-specific question answering.

\paragraph{Replacing Orchestration with MCP Tools}

The port is a single MCP server exposing thirty-seven tools. Twenty-five Operator tools expose the beamline acquisition commands---\texttt{measure},
the absolute and relative motor moves, \texttt{set\_ramp\_rate} and
\texttt{set\_temperature}, \texttt{align}, \texttt{initialize\_sample}, and so
on---each returning the canonical Bluesky snippet for one operation. Nine Analyst
tools return the SciAnalysis protocol strings, and three tools cover the
note-taking, gpCAM, and xiCAM hooks.  Table~\ref{tab:vision-tools} maps the surviving tools to the cog or
hook each came from.

The six cogs, the \texttt{cog\_manager} and its input-channel dispatch, the three
deterministic workflows, the Classifier's LLM routing, the
dynamic prompt builder, and the SQLite logging are all removed. Task
decomposition, routing between capabilities, and control-flow authoring are
supplied by the single coding-agent session. As in the other three case studies,
the Classifier has no counterpart tool: routing across the two cogs and three hooks
(Operator, Analyst, Note-taker, gpCAM, xiCAM) is performed by the coding agent
selecting the appropriate tool. The Transcriber is outside the scope of this port: a fine-tuned
speech model is a domain artifact in its own right rather than an orchestration
concern, and could be added as a transcription tool if voice input were required.

\begin{table}[htbp]
\centering
\caption{VISION: MCP tools and the cog or hook each came from in the original
implementation~\cite{Mathur2025-dp}. The port is a single server exposing all
thirty-seven tools. The tool count is unchanged from the original (37): VISION's
capability surface contained no coordination-only tools, so what the port removes
is the surrounding cog/workflow/classifier orchestration, not tools.}
\label{tab:vision-tools}
\footnotesize
\setlength{\tabcolsep}{3.5pt}
\renewcommand{\arraystretch}{1.25}
\begin{tabularx}{\textwidth}{@{}
    >{\raggedright\arraybackslash}p{0.70\textwidth}
    >{\raggedright\arraybackslash}X@{}}
\toprule
\textbf{MCP tool(s)} & \textbf{Original cog / hook} \\
\midrule
\texttt{initialize\_sample}, \texttt{set\_sample\_name} & Operator \\
\texttt{measure}, \texttt{snap}, \texttt{measure\_incident\_angle}, \texttt{measure\_incident\_angles}, \texttt{measure\_time\_series}, \texttt{series\_measure}, \texttt{measure\_spots} & Operator \\
\texttt{move\_x\_abs}, \texttt{move\_y\_abs}, \texttt{set\_incident\_angle}, \texttt{set\_phi\_abs}, \texttt{move\_x\_rel}, \texttt{move\_y\_rel}, \texttt{move\_theta\_rel}, \texttt{move\_phi\_rel}, \texttt{set\_origin}, \texttt{where\_sample}, \texttt{align} & Operator \\
\texttt{set\_ramp\_rate}, \texttt{set\_temperature}, \texttt{get\_temperature} & Operator \\
\texttt{abort}, \texttt{select\_detector} & Operator \\
\midrule
\texttt{thumbnails}, \texttt{circular\_average}, \texttt{q\_image}, \texttt{qr\_image}, \texttt{sector\_average}, \texttt{linecut\_qr}, \texttt{linecut\_qz}, \texttt{linecut\_angle}, \texttt{circular\_average\_q2I\_fit} & Analyst \\
\midrule
\texttt{record\_note} & Note-taker hook \\
\texttt{start\_gpcam} & gpCAM hook \\
\texttt{launch\_xicam} & xiCAM hook \\
\midrule
\multicolumn{1}{r}{\textbf{Total tools}} & \textbf{37} \\
\bottomrule
\end{tabularx}
\end{table}

\paragraph{Reproduced Experiment: Natural-language Beamline Command Generation}
\label{sec:exp-vision-beamline}

\begin{quote}
\itshape
\textbf{Prompt:} ``Measure the sample for 1\,s (every 10\,s), do this for
1 min.''
\end{quote}

This is the worked example of structured control-flow code generation printed as
Box~1 of the VISION paper~\cite{Mathur2025-dp}, reproduced here through the MCP port.
Unlike the atomistic-simulation experiments above, the quantity being reproduced
is not a numerical result but generated instrument-control code. The coding agent resolves the command using the single
beamline server, together with the port's \texttt{CLAUDE.md}, which documents beamline code
conventions and example control-flow patterns (its example for this command uses a \texttt{for} loop). It selects the \texttt{measure} tool, supplies the
exposure time extracted from the prompt, and writes the surrounding
\texttt{while} loop and timing logic in ordinary Python. No Classifier cog
selects the capability and no workflow sequences the step; routing and control
flow are the coding agent's own.

Figure~\ref{fig:vision-box1} shows the two outputs side by side. The Operator
cog's code, printed as Box~1 of the VISION paper (generated by Claude-3.5-Sonnet
through the cog pipeline), and the MCP port's code are identical.
The command admits several accepted ground-truth forms in VISION's evaluation set
(both \texttt{for}- and \texttt{while}-based loops); the port lands on the same
\texttt{while time.time()} form the paper reports. Two further commands from VISION's evaluation sets are reproduced in
Appendix~\ref{sec:appendix-exp-vision-commands}.

\begin{figure}
\centering
\begin{minipage}[t]{0.48\linewidth}
{\footnotesize (a) Original VISION Operator cog}
\footnotesize
\begin{verbatim}
import time

start_time = time.time()
end_time = start_time + 60

while time.time() < end_time:
    loop_start = time.time()
    sam.measure(1)
    elapsed = time.time() - loop_start
    if elapsed < 10:
        time.sleep(10 - elapsed)
\end{verbatim}
\end{minipage}\hfill
\begin{minipage}[t]{0.48\linewidth}
{\footnotesize (b) MCP port: \texttt{beamline} + agent}
\footnotesize
\begin{verbatim}
import time

start_time = time.time()
end_time = start_time + 60

while time.time() < end_time:
    loop_start = time.time()
    sam.measure(1)     # measure tool
    elapsed = time.time() - loop_start
    if elapsed < 10:
        time.sleep(10 - elapsed)
\end{verbatim}
\end{minipage}
\caption{Beamline-command code generation for the prompt
``Measure the sample for 1\,s (every 10\,s), do this for 1 min.'' (a) The
original VISION Operator cog output, reproduced from Box~1 of Mathur et
al.~\cite{Mathur2025-dp}. (b) The MCP-ported pipeline: the coding agent obtains the
beamline operation \texttt{sam.measure(1)} from the \texttt{measure} tool and
authors the surrounding control flow natively. The two are identical.}
\label{fig:vision-box1}
\end{figure}

\subsection{Part II: Constructing PUKs from Scratch}
\label{sec:construction}

The preceding case studies took existing multi-agent systems and removed their orchestration, showing that the scientific capability underneath survives as a set of PUKs. This section asks the reverse question: how much human effort does it take to have a coding agent build PUKs from scratch, and what do you give up or gain by supervising that construction more or less closely? We approach
this through a single target and a controlled variable. The target is
one result from a coarse-grained molecular-dynamics study of
block-copolymer thin films~\cite{Bae2023-um}. The variable is the
amount of human effort and supervision invested in the build: how much
of the workflow a coding agent is asked to encapsulate into a PUK in
a single pass, ranging from a fully decomposed, subtask-by-subtask
build, verified at each stage, to a single, largely unattended pass
over the whole task. Unlike the systems above, the capabilities here
are produced as \new{agent skill files (plain-text files of instructions, optionally bundled with scripts, that a coding agent reads when they are relevant to the task) \cite{anthropic2025skills}} rather than MCP tools, which exercises the
same PUK abstraction in a different concrete form. As in Part I, Claude Code is the coding agent used throughout.

\subsubsection{Target and construction regimes}
\label{sec:construction-setup}

The original paper ~\cite{Bae2023-um} studies A--B diblock-copolymer films on a chemically uniform
substrate and reports, for each combination of composition $f_A$,
interaction asymmetry $\alpha$, and substrate preference $\Gamma$,
whether the morphology orients vertically or horizontally. The reported
observable is the vertical fraction $f_V$. We select a single simulation for a reproduction test, the symmetric
reference case $f_A = 0.5$, $\alpha = 0$, $\Gamma = 0.5$, which the
paper reports as vertical. The simulation follows the paper's protocol:
1800 chains of $N = 20$ beads on a hexagonal substrate in a
$57 \times 57 \times 90\,\sigma$ box, equilibrated under NVT at
$T = 1.2\,\varepsilon/k_B$ and then cooled to
$T = 0.8\,\varepsilon/k_B$.

We build this capability under three regimes that differ in how much
effort and human supervision goes into the build, and in the
information available to Claude Code. We refer to the granularity of this delegation as the \emph{step size}: the amount of the task handed to Claude Code, and left to carry out using its own judgment. A small step size means the human breaks the task into many small, individually checked pieces; a large step size means the human hands over a large portion of the task at once and lets the agent decide how to carry it out. 

The \emph{step-by-step} regime is the most human-effort-intensive and most closely supervised of the three, and thus has the smallest step size: the workflow is decomposed by hand into subtasks---fetching an initial configuration, relabelling beads to a target composition, generating the LAMMPS input, running the equilibration cascade, and rendering snapshots---Claude Code builds a separate skill for each one, and the human verifies it before the next is started. The \emph{paper + corpus} regime asks for far less human effort and uses a larger step size: Claude Code is given the whole task in a single prompt together with access to the original researcher's data corpus (input generators, analysis scripts, prior simulation outputs, etc.), with explicit instructions to reuse the researcher's own scripts where they exist and to treat the corpus as the primary source of procedural knowledge, and builds the capability in one largely unattended pass. The \emph{paper only} regime asks for the least human effort and uses the largest step size of the three: it is given a shorter prompt with only the paper attached, and must reconstruct the method from the text alone. The full prompts used for the paper + corpus and paper only regimes are given in Appendix~\ref{sec:appendix-construction-prompts}.

Each regime is evaluated in two parts reported separately below: first, how closely the constructed PUK matches the reference procedure the researcher actually followed --- the \emph{construction fidelity}; and second, once the constructed PUK is used by Claude Code to run the target simulation, how the resulting \emph{output quality} compares across regimes.

\subsubsection{Construction Outcomes}
\label{sec:part2-results}

\paragraph{Construction fidelity.}
Table~\ref{tab:construction-regimes} summarizes the three construction regimes, ordered by decreasing human input, with the researcher's own manual work included as an additional top row for ground-truth reference. As step size increases,
wall-clock time and human effort fall sharply---from weeks of
supervised, verified construction to a single unattended pass of
minutes to hours---while correctness decreases gradually. 
The step-by-step build stays closest to the reference because each
skill is checked before the next is built, but it is the slowest and
most token-intensive, and it does not test how much Claude Code
can handle on its own. The two single-pass builds recover most of the procedure;
their deviations are confined to details the paper under-specifies (the
temperature schedule in both, and the box size in the paper-only case).

\begin{table}[htbp]
\centering
\caption{PUK construction under four regimes, ordered by decreasing
human input (top to bottom). \emph{Human} is a reference point---the
researcher's own work---not an agent build; its result is the ground
truth against which the others are judged. Correctness figures are
approximate qualitative assessments, not measured scores.}
\label{tab:construction-regimes}

\footnotesize
\setlength{\tabcolsep}{4pt}
\renewcommand{\arraystretch}{1.25}

\begin{tabularx}{\textwidth}{@{}
    >{\raggedright\arraybackslash}p{0.105\textwidth}
    >{\raggedright\arraybackslash}p{0.075\textwidth}
    >{\raggedright\arraybackslash}p{0.105\textwidth}
    >{\raggedright\arraybackslash}X
    >{\raggedright\arraybackslash}X
    >{\raggedright\arraybackslash}X@{}}
\toprule
\textbf{Approach}
  & \textbf{Time taken}
  & \textbf{Correct-ness}
  & \textbf{Mistakes}
  & \textbf{Pros}
  & \textbf{Cons} \\
\midrule

Human
  & Months
  & 100\%
  & ---
  & Ground truth
  & Slowest \\

\addlinespace

Step-by-step
  & Weeks
  & $\sim$100\%
  & ---
  & Each step is verified before the next, so the result stays
    anchored to ground truth
  & Slow; underestimates what Claude Code can do in one step;
    highest token cost (many turns, repeated context) \\

\addlinespace

Paper + corpus
  & 30 min
  & $\sim$90\%
  & Incorrect temperature schedule
  & Larger step size; fastest
  & Less confidence---fewer checkpoints to verify against \\

\addlinespace

Paper only
  & 2 hours
  & $\sim$80\%
  & Incorrect temperature schedule; wrong box size
  & Largest step size; faster than step-by-step
  & Least confidence---nothing verified along the way \\

\bottomrule
\end{tabularx}
\end{table}

\begin{figure}[htbp]
\centering
\begin{subfigure}{\textwidth}
\centering
\includegraphics[width=\textwidth]{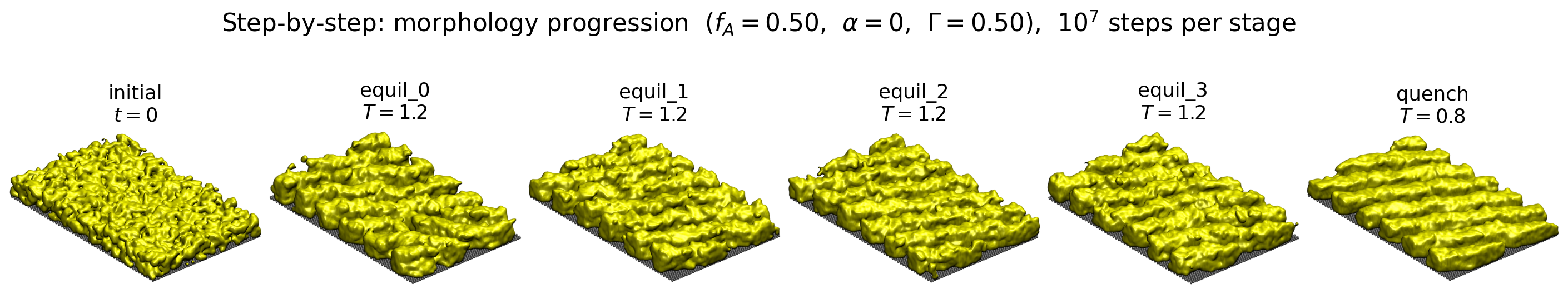}
\caption{Step-by-step.}
\label{fig:bcp-morphology-sbs}
\end{subfigure}

\vspace{1em}

\begin{subfigure}{\textwidth}
\centering
\includegraphics[width=\textwidth]{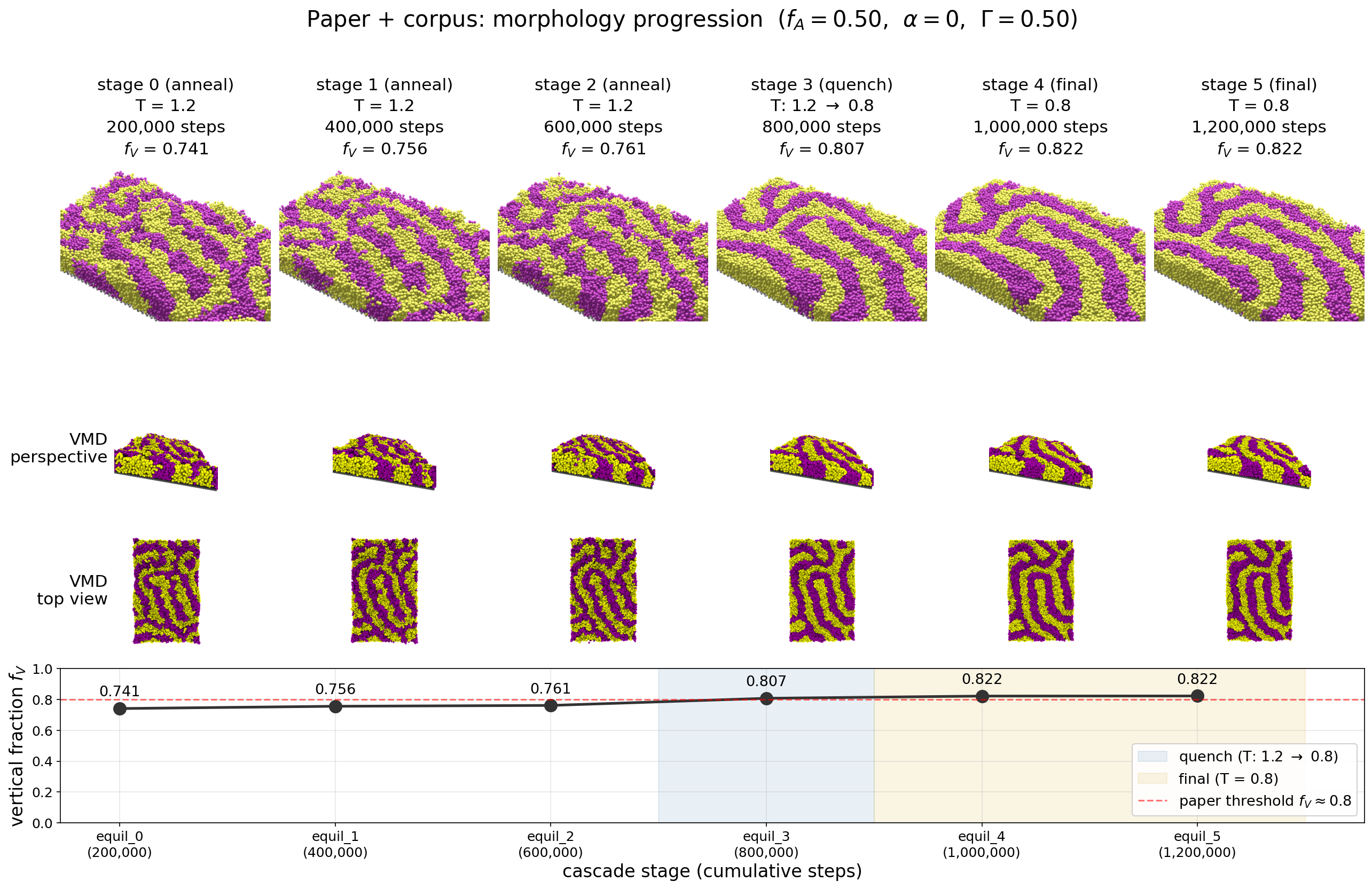}
\caption{Paper + corpus.}
\label{fig:bcp-morphology-corpus}
\end{subfigure}

\vspace{1em}

\begin{subfigure}{\textwidth}
\centering
\includegraphics[width=\textwidth]{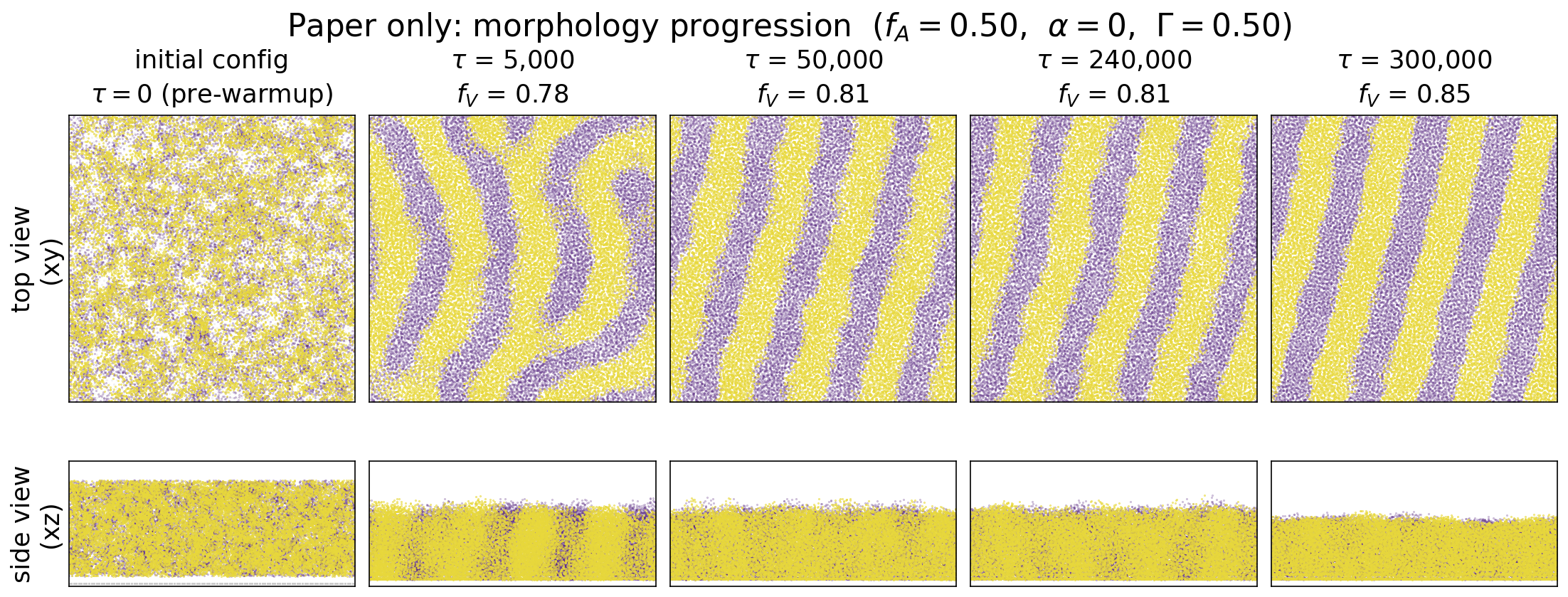}
\caption{Paper only.}
\label{fig:bcp-morphology-paper}
\end{subfigure}
\caption{Morphology progression for the reproduced point
($f_A = 0.5$, $\alpha = 0$, $\Gamma = 0.5$), one panel per construction
regime, from the initial disordered configuration (left) to the cooled
final state (right). In every regime the film develops vertical
lamellae with $f_V$ rising above the paper's $0.8$ threshold. Each
panel is the corresponding build's own visualization output, so render
style and the number of stages shown differ between panels.}
\label{fig:bcp-morphology}
\end{figure}

\paragraph{Output quality.}
The constructed PUKs are then made available to Claude Code, which uses them to run the simulations. Running the constructed capability end to end reproduces the paper's
reported simulation morphology in all three regimes.
Figure~\ref{fig:bcp-morphology} shows the equilibration progression
produced by each build, from the initial disordered configuration to
the cooled final state. In every case the film develops vertically
oriented lamellae and the vertical fraction rises above the paper's
$0.8$ threshold, matching the paper's classification of this point as
vertical. The qualitative result is the same across the three
construction paths, and---for the two single-pass builds---is unchanged
by the setup deviations noted above: despite the temperature-schedule
and box-size differences, both still reproduce the correct vertical
morphology. Each panel is the native visualization output of the
corresponding build; the differing render styles reflect the
independent visualization choices each build made. 

All three panels of Figure~\ref{fig:bcp-morphology} show the morphology
correctly, but they differ in how much they show. The step-by-step
figure is correct and readable, though less rich than the paper +
corpus figure: it shows single-geometry surface renders with limited
annotation. The paper + corpus figure adds photorealistic
renders, two further viewing angles, per-stage $f_V$ values, and an
$f_V$-versus-stage plot with the paper's threshold marked. The difference in richness of the final outputs could be attributed to the amount of freedom each regime gave the agent
during skill-building, which carries through to the skills it produces
and, downstream, to what those skills can render. In the step-by-step
case, each skill's scope was fixed in advance by the human
decomposition, so the agent gathered only what that scope required:
five files from the corpus, exactly the ones its skills name---two
initial configurations and an input template for
\texttt{fetch-bcp-canonical}, the \texttt{bcp\_md} model module for
\texttt{relabel-bcp-canonical} and
\texttt{generate-lammps-input-script}, and a single VMD script for
\texttt{visualize-bcp-simulation}. The resulting visualization skill is
correspondingly narrow: it covers VMD only, produces one image per
call, and rules out multi-panel figures; no skill in the set computes
$f_V$. In the paper + corpus case, the task was left more open-ended by design, so the
agent explored the corpus more widely, downloading 96 files which included
the researcher's rendering pipelines (\texttt{lmp2pov.py} for POV-Ray
and the VMD Tcl scripts) and analysis code (the
\texttt{TRJ2fractionalarea} routine for $f_V$, and fourteen analysis
notebooks). The skill it wrote is broader in the same way, describing
both renderers, the $f_V$ calculation, and the use of a montage for
tiled figures --- and it is this broader skill that the richer figure
draws on when it is later used. The paper-only build was the most open-ended of the
three, but it had no corpus to explore: with only the paper available,
it wrote both its renderer and its $f_V$ calculation (from the paper's
Eq.~8) itself, producing a plain bead-scatter panel that is still
correctly annotated. 

Broadly, the task in this part of the study was to have a coding agent understand how a researcher ran a particular simulation and distill that working knowledge into PUKs — in this case, skill files that any coding agent could later use to reproduce the simulation. We treat this as a representative task for drawing broader lessons about how to work with coding agents, rather than as a benchmark in its own right. In the step-by-step regime, the researcher uses their own judgment to decide that the task is too complex to hand off whole, and decomposes it in advance into smaller steps for the agent to execute individually. This provides tight control, but reflects an assumption about the agent's limits and underutilizes a central capability of modern coding agents: their ability to decompose and execute complex, multi-step tasks themselves, in whatever way suits the task, not necessarily the way a human would have. The single-pass regimes delegate at a higher level, handing the agent the whole task at once and letting it decide how to break the work down itself. Even so, they still recover most of the procedure and reproduce the correct morphology, at a fraction of the time and effort.

This demonstrates that modern coding agents can handle complex, multi-step scientific tasks largely on their own, and the practical implication is that researchers should default to delegating more, not less. The two single-pass regimes also show that this delegation works better with good grounding. Paper + corpus, which gives the agent the researcher's own scripts and conventions alongside the paper, completes the task in 30 minutes with only a minor error. Paper only, given just the paper, still completes the task and reaches the correct result, but takes two hours longer and makes more mistakes in the details (the temperature schedule and the box size). The lesson, then, is not that supervision no longer matters --- it's that the right place to spend it is on giving coding agents good grounding, not on pre-decomposing the task for them.

\section{Conclusion}
\label{sec:conclusion}

Recent advances in coding agents warrant a change in how we think about designing and building agentic systems for science. Earlier ideas like \new{hand-built} orchestration layers and personas were, in essence, ways of working around the limitations of earlier models: orchestration compensated for the lack of a harness capable of carrying out multi-step tasks on its own, and personas compensated for a model's limited ability to coordinate multiple tools and roles within a single context. Modern coding agents have much less of either limitation. However, the current coding agent architecture (a model backbone with a harness) still leaves the domain- and task-specific know-how needed to carry out a scientific task outside the agent, and that still needs to be supplied. To bridge this gap, we introduce the paradigm of PUKs: a framework-agnostic, directly invocable packaging of scientific knowledge, with no fixed or prescribed form. A PUK is meant to capture any kind of domain- or task-specific knowledge that an agent could not otherwise be expected to intuit on its own.

We make the case for this paradigm in two parts. First, across four published systems, spanning three orchestration frameworks and four coordination topologies, removing the \new{hand-built} orchestration layer entirely and exposing the underlying scientific knowledge directly as PUKs to a single coding agent reproduces the original results. While hand-built orchestration may still have a place in certain scenarios — for example, in high-stakes settings where the exact sequence of steps must be guaranteed and independently verifiable, or \new{where distinct, persistent roles are useful~\cite{luthra2026auditable}} — for scientific workflows like the ones studied here, the lasting effort lies in building good PUKs, not in the \new{hand-built} orchestration layer that used to surround them.

Second, we use a coding agent, under decreasing degrees of human supervision—from a supervised staged build to a largely unattended single pass—to construct PUKs from scratch for a new target, a block-copolymer thin-film molecular-dynamics study. We evaluate both how closely the resulting PUKs recover the researcher’s procedure and what happens when a coding agent subsequently uses them to reproduce a target simulation. Step-by-step supervision produces the closest procedural match, but at substantial cost in time and effort, and constrains the construction to a decomposition fixed by the human in advance. Larger-step delegation gives the agent more freedom to decide what knowledge to capture and how to organize it, but that freedom is most effective when paired with good grounding: access to the researcher’s underlying corpus allows the agent to recover most of the procedure while also constructing a broader capability that supports richer downstream analysis and visualization. Despite differences in construction fidelity and output richness, all three resulting PUKs reproduce the correct simulation morphology. Together, these results suggest that the goal is not simply to minimize supervision, but to provide strong grounding while preserving enough flexibility for the agent to determine how best to use it.

Moving forward, our results suggests a simpler way to build scientific agent systems: extend existing coding agents with PUKs rather than engineering new agent roles and workflows around them. A PUK can take whatever form best captures the missing capability---an MCP tool or server, a skill file, a resource, a curated set of publications, documentation of best practices, vetted scripts, or another representation of executable or procedural knowledge. Once connected to a coding agent, these capabilities can be discovered, invoked, and composed as needed for a research problem. The resulting system is not a hard-coded pipeline that executes a fixed sequence of steps; it is a general coding agent with an
extended set of domain capabilities, free to plan, select tools, and
compose them however a given task requires, the same way a human
researcher draws on the instruments and methods available to them.
This is the direction we see this work pointing: building PUKs, not
\new{bespoke} orchestration, as the path to coding agents that can carry out
scientific research autonomously.

\section*{Conflicts of interest}
There are no conflicts to declare.

\section*{Data and Code Availability}

All data and code used in this work are publicly available at: \\
\texttt{https://github.com/CFN-softbio/PUK}. \\

\section*{Acknowledgments}

This research was performed by the Center for Functional Nanomaterials (CFN), which is a U.S. Department of Energy Office of Science User Facility, at Brookhaven National Laboratory under Contract No. DE-SC0012704.

\bibliographystyle{plain}
\bibliography{paperpile, references}

\appendix

\section{Full Agent Rosters and Stripped Components}
\label{sec:appendix-rosters}

This appendix gives the complete agent-by-agent detail underlying
the condensed case studies in Section~\ref{sec:case-studies}: the
full roster of every agent in each original system (AutoGen class
or LangGraph pattern, model tier, role), and the full list of
functions or subsystems that were stripped in the port along with
what substitutes for them. 

\subsection{AtomAgents}
\label{sec:appendix-atomagents}

\begin{table}[htbp]
\centering
\caption{AtomAgents: agent roster in the original AutoGen
implementation, per Ghafarollahi and Buehler~\cite{Ghafarollahi2024-ti}.
The paper individually profiles the first nine agents below; the
remaining five \texttt{UserProxyAgent} relay/executor roles are
described only generically in the paper's Methods section, so their
names here follow the implementation.}
\label{tab:atomagents-agents}
\footnotesize
\setlength{\tabcolsep}{3.5pt}
\renewcommand{\arraystretch}{1.25}
\begin{tabularx}{\textwidth}{@{}
    >{\raggedright\arraybackslash}p{0.22\textwidth}
    >{\raggedright\arraybackslash}p{0.28\textwidth}
    >{\raggedright\arraybackslash}X@{}}
\toprule
\textbf{Agent} & \textbf{AutoGen class} & \textbf{Role} \\
\midrule
\emph{Scientist}         & \texttt{AssistantAgent}                  & Domain knowledge retrieval and literature-grounded reasoning \\
\emph{Assistant}    & \texttt{AssistantAgent}                  & Computational setup, parameter selection, tool dispatch \\
\emph{Engineer}          & \texttt{AssistantAgent}                  & Direct execution of scientific simulation tools \\
\emph{Coder}             & \texttt{AssistantAgent}                  & Authors Python scripts for plotting and post-processing \\
\emph{Planner}           & \texttt{AssistantAgent}                  & High-level task decomposition into sub-goals \\
\emph{Critic}            & \texttt{AssistantAgent}                  & Result validation and error analysis \\
\emph{Plot\allowbreak\_analyzer} & \texttt{Multimodal\allowbreak Conversable\allowbreak Agent} & Analyzes images (dislocation cores, fracture surfaces, plots) \\
\emph{Assistant\allowbreak\_knowledge\allowbreak\_retrieval} & \texttt{Retrieve\allowbreak Assistant\allowbreak Agent} & RAG-based literature answering \\
\emph{Reviewer\allowbreak\_knowledge\allowbreak\_retrieval} & \texttt{Retrieve\allowbreak Assistant\allowbreak Agent} & Validates retrieved literature snippets are on-topic \\
\emph{admin}             & \texttt{UserProxyAgent} & Top-level entry point; initiates the primary workflow chats \\
\emph{admin\_core}       & \texttt{UserProxyAgent} & Executes tools registered against the core reasoning agents \\
\emph{admin\_plan}       & \texttt{UserProxyAgent} & Initiates the planning group chat \\
\emph{coder\_user}       & \texttt{UserProxyAgent} & Initiates the code-writing chat; executes the coder's Python \\
\emph{ragproxyagent}     & \texttt{Retrieve\allowbreak User\allowbreak Proxy\allowbreak Agent} & Initiates the retrieval group chat; queries ChromaDB \\
\bottomrule
\end{tabularx}
\end{table}

\FloatBarrier

\begin{table}[htbp]
  \centering                                                  
  \caption{AtomAgents: capabilities and orchestration roles from the
  original that were stripped in the MCP port, per Ghafarollahi and
  Buehler~\cite{Ghafarollahi2024-ti}. All were tied to the AutoGen
  multi-agent orchestration layer rather than to the underlying LAMMPS
  simulations.}
  \label{tab:atomagents-stripped}
  \footnotesize
  \setlength{\tabcolsep}{3.5pt}                               
  \renewcommand{\arraystretch}{1.25}
  \begin{tabularx}{\textwidth}{@{}
      >{\raggedright\arraybackslash}p{0.26\textwidth}
      >{\raggedright\arraybackslash}p{0.34\textwidth}
      >{\raggedright\arraybackslash}X@{}}
  \toprule
  \textbf{Stripped function} & \textbf{Role in original} & \textbf{Substitute in port} \\
  \midrule
  \texttt{plan\allowbreak\_task} & Delegates task decomposition to the planning group chat & Not
  needed; the coding agent plans natively \\
  \texttt{computation\allowbreak\_task} & Wrapper that spawns an execution group chat for a
  property & Not needed; the simulation tools it fronted are exposed directly to the coding agent
  \\
  \texttt{computation\allowbreak\_task\allowbreak\_surface\allowbreak\_energy} & Same, specialized
  for surface energy & Not needed; \texttt{surface\_energy\_simulation} is exposed directly \\
  \texttt{computation\allowbreak\_task\allowbreak\_screw\allowbreak\_dislocation} & Same,
  specialized for screw-dislocation construction & Not needed; \texttt{create\_screw\_dislocation}
  is exposed directly \\
  \texttt{computation\allowbreak\_task\allowbreak\_NEB} & Same, specialized for NEB simulations &
  Not needed; \texttt{neb\_screw\_simulation} is exposed directly \\
  \texttt{analyze\allowbreak\_screw\allowbreak\_core} & Delegates image analysis to the
  Plot\_analyzer agent & Coding agent reads the DD map directly \\
  \texttt{analyze\allowbreak\_plot} & Delegates plot interpretation to the Plot\_analyzer agent &
  Coding agent reads the plot directly \\
  \texttt{save\allowbreak\_image\allowbreak\_data} & Delegates plot generation to the Coder agent &
  Coding agent authors the plotting code itself \\
  \texttt{save\allowbreak\_csv\allowbreak\_data} & Delegates CSV writing to the Coder agent &
  Coding agent's built-in file write \\
  \texttt{retrieve\allowbreak\_knowledge} & Delegates literature retrieval to the RAG group chat &
  Coding agent's native web search and document reading; a retrieval MCP server if a larger corpus
  is needed \\
  \texttt{multiply\allowbreak\_calculator} & Numeric helper to compensate for LLM arithmetic errors
  & Not needed; arithmetic is done in the tools or by the coding agent \\
  \bottomrule
  \end{tabularx}
  \end{table}

\subsection{LAMMPS-Agents}
\label{sec:appendix-lammps}

\begin{table}[htbp]
\centering
\caption{LAMMPS-Agents: agent roster as described in the original paper. Source: Table 1 of Vriza et al.~\cite{Vriza2026-gp}.}
\label{tab:lammps-agents}
\small
\setlength{\tabcolsep}{3.5pt}
\renewcommand{\arraystretch}{1.10}

\begin{tabularx}{\textwidth}{@{}
    >{\raggedright\arraybackslash}p{0.30\textwidth}
    >{\raggedright\arraybackslash}X@{}}
\toprule
\textbf{Agent role} & \textbf{Description (as stated in the paper)} \\
\midrule
Structure creation agent & Creates the appropriate structure file. \\
Potential agent & Identifies the correct potential files and checks their validity; can download files from known resources; collaborates with the web scraper agent when a Google search is required to find the file. \\
Web scraper agent & Data extraction (e.g., CIFs, potential files, thermophysical constants); fetches known lattice parameters, elastic constants, and empirical potentials, and validates them against computed values. \\
LAMMPS input agent & Generates the LAMMPS input file tailored to the property prediction requested by the user. \\
LAMMPS input reviewer agent & Reviews LAMMPS input files when an execution error appears and provides feedback and corrections. \\
Elastic constants agent & Handles calculations for elastic constants. \\
Phonopy agent & Handles calculations for phonon dispersion. \\
Results analysis agent & With integrated vision: analyzes simulation results by checking output files; vision-based analysis (e.g., melting-simulation image inspection) runs on GPT o3. \\
HPC agent & Works on an HPC cluster (the Carbon cluster). \\
Melting point calculation agent & Handles calculations for melting-point estimation. \\
Administrator with integrated executor & Coordinates interactions between the human user and the agents; executes the functions associated with the agents. \\
\bottomrule
\end{tabularx}
\end{table}

\begingroup
\footnotesize
\setlength{\tabcolsep}{4pt}
\renewcommand{\arraystretch}{1.25}
\begin{longtable}{@{}
    >{\raggedright\arraybackslash}p{0.26\textwidth}
    >{\raggedright\arraybackslash}p{0.30\textwidth}
    >{\raggedright\arraybackslash}p{0.34\textwidth}@{}}
\caption{LAMMPS-Agents: the original role and functions that have no
port equivalent, grouped by why they were removed.
Source: agent bindings in \texttt{src/tools/function\_registry.py} of
the public implementation~(ANL-NST/LAMMPS-Agents).}
\label{tab:lammps-stripped} \\
\toprule
\textbf{Stripped role/function} & \textbf{Role in original} & \textbf{Substitute in port} \\
\midrule
\endfirsthead

\multicolumn{3}{c}{\tablename\ \thetable{} -- continued from previous page} \\
\toprule
\textbf{Stripped role/function} & \textbf{Role in original} & \textbf{Substitute in port} \\
\midrule
\endhead

\midrule
\multicolumn{3}{r}{\textit{continued on next page}} \\
\endfoot

\bottomrule
\endlastfoot

\multicolumn{3}{@{}l}{\emph{Coordination role (1)}} \\
\midrule
Administrator with integrated executor & Coordinates interactions between the user and the agents; executes the functions associated with the agents & Coding agent's native session control and tool execution \\
\midrule

\multicolumn{3}{@{}l}{\emph{Generic file-I/O helpers (8)}} \\
\midrule
\texttt{list\allowbreak\_files}                     & Enumerate arbitrary files in workspace & Coding agent's native directory listing
(\texttt{ls}, \texttt{Glob}) \\
\texttt{list\allowbreak\_elastic\allowbreak\_files}            & Enumerate elastic-run output files & Coding agent's file listing + per-server
\texttt{list\_*} tools \\
\texttt{list\allowbreak\_images\allowbreak\_in\allowbreak\_workdir}       & Enumerate rendered image files & Coding agent's file listing \\
\texttt{read\allowbreak\_file\allowbreak\_content}             & Read a file's contents & Coding agent's built-in file read \\
\texttt{read\allowbreak\_file\allowbreak\_section}             & Read a range of lines from a file & Coding agent's built-in file read with line offsets \\
\texttt{read\allowbreak\_log\allowbreak\_file}                 & Read a LAMMPS log file & Coding agent's built-in file read \\
\texttt{save\allowbreak\_file\allowbreak\_content}             & Write arbitrary content to a file & Coding agent's built-in file write \\
\texttt{run\allowbreak\_command}                    & Execute an arbitrary shell command & Coding agent's built-in shell tool \\
\midrule
\multicolumn{3}{@{}l}{\emph{Search-and-fallback heuristics for potential lookup (6)}} \\
\midrule
\texttt{auto\allowbreak\_find\allowbreak\_potential}           & Cascading fallback chain across known potential sources & User supplies a potential
file path or URL directly; coding agent's web search covers ad-hoc lookup \\
\texttt{try\allowbreak\_known\allowbreak\_sources}             & Try downloading from a hard-coded list of sources & Same \\
\texttt{search\allowbreak\_github\allowbreak\_potentials}      & Search LAMMPS GitHub repo for potential files & Coding agent's
\texttt{WebSearch}/\texttt{WebFetch} \\
\texttt{search\allowbreak\_openkim}                 & Query OpenKIM's database & Same, or the surviving \texttt{download\_from\_openkim} when
a model ID is known \\
\texttt{download\allowbreak\_from\allowbreak\_url}             & Generic URL fetch primitive & Coding agent's \texttt{WebFetch}; surviving
\texttt{download\_potential} for the specific case of potential files \\
\texttt{verify\allowbreak\_download\allowbreak\_success}       & Check that a download succeeded & Coding agent verifies via file existence and format check \\
\midrule
\multicolumn{3}{@{}l}{\emph{Workflow-gating checks (2)}} \\
\midrule
\texttt{check\allowbreak\_workflow\allowbreak\_status}         & Precondition check the LAMMPS input agent ran before generating an input file: ``is the
potential valid, is the structure ready?'' & Subsumed by the coding agent's tool-selection reasoning \\
\texttt{save\allowbreak\_lammps\allowbreak\_input}             & Save an LLM-synthesized LAMMPS input file to disk & Not needed; the port's
\texttt{generate\_*\_input} tools write files directly via deterministic templating \\
\midrule
\multicolumn{3}{@{}l}{\emph{Overlapping analysis and helper functions (6)}} \\
\midrule
\texttt{analyze\allowbreak\_results}                & Generic results analyzer over unspecified output files & Coding agent reads the parsed
CSVs from \texttt{parse\_lammps\_log} and \texttt{extract\_*} and reasons directly \\
\texttt{analyze\allowbreak\_solid\allowbreak\_liquid\allowbreak\_interface} & Melting-simulation interface analyzer & Same \\
\texttt{analyze\allowbreak\_melting\allowbreak\_point\allowbreak\_simulation} & End-to-end melting-simulation interpreter & Same, plus the surviving
\texttt{plot\_melting\_analysis} \\
\texttt{analyze\allowbreak\_melting\allowbreak\_point\allowbreak\_plots}  & Vision-agent-backed plot inspector for melting-simulation frames & Coding agent ingests
images natively \\
\texttt{find\allowbreak\_and\allowbreak\_analyze\allowbreak\_all\allowbreak\_outputs} & Discover and analyze every output file in the workspace & Coding agent's file listing
+ parsed-CSV reasoning \\
\texttt{save\allowbreak\_potential}                 & Write-time helper for the potential agent & Not needed; potentials are supplied by the
user or fetched by the surviving \texttt{download\_*} tools \\

\end{longtable}
\endgroup

\subsection{DREAMS}
\label{sec:appendix-dreams}

\begin{table}[htbp]
  \centering
  \caption{DREAMS: agent roster in the original LangGraph
  implementation. The paper (Wang et al.) describes the four-agent
  architecture and each agent's role in prose and in Fig.~1, but does
  not itemize individual tool bindings; this roster is drawn from the
  public implementation (BattModels/material\_agent) for readers who
  want to verify the mapping. The Convergence Agent is the one agent that
  is not a graph node: the paper describes it as a child agent of the DFT
  Agent, implemented as an LLM embedded inside the DFT Agent's
  \texttt{get\_convergence\_suggestions} tool.}
  \label{tab:dreams-agents}
  \footnotesize
  \setlength{\tabcolsep}{4pt}
  \renewcommand{\arraystretch}{1.25}
  \begin{tabularx}{\textwidth}{@{}>{\raggedright\arraybackslash}p{0.18\textwidth}
                                  >{\raggedright\arraybackslash}p{0.30\textwidth}
                                  >{\raggedright\arraybackslash}X@{}}
  \toprule
  \textbf{Agent} & \textbf{LangGraph pattern} & \textbf{Role} \\
  \midrule
  \emph{Supervisor}   & Structured-output classifier (\texttt{Plan} $\cup$ \texttt{Response}) & Plans,
  revises the plan, routes to the next worker, decides termination \\
  \emph{DFT\_Agent}   & ReAct loop (\texttt{create\_react\_agent}) &
  Generates QE inputs, runs convergence and EOS tests, computes lattice constants, formation energies, BEEF analysis \\
  \emph{HPC\_Agent}   & ReAct loop (\texttt{create\_react\_agent}) &
  Submits jobs to SLURM, monitors status, records resource recommendations \\
  \midrule
  \emph{Convergence Agent} & LLM embedded in a DFT Agent tool (not a graph node) & Child agent of the DFT Agent;
  reads a failed job's QE input, output, and log files and suggests parameter fixes, inside \texttt{get\_convergence\_suggestions} \\
  \bottomrule
  \end{tabularx}
  \end{table}

\FloatBarrier

\begin{table}[htbp]
\centering
\caption{DREAMS: components from the original that were stripped
in the MCP port. All were tied to the LangGraph orchestration
layer rather than to the underlying Quantum ESPRESSO calculations.
As with Table~\ref{tab:dreams-agents},
several rows (routing-schema class names, bind-time tool partitioning,
and the control infrastructure) reflect implementation detail not
itemized in the paper and are included here as a verification aid
for readers comparing against the public repository.}
\label{tab:dreams-stripped}
\small
\setlength{\tabcolsep}{4pt}
\renewcommand{\arraystretch}{1.08}
\begin{tabularx}{\textwidth}{@{}>{\raggedright\arraybackslash}p{0.22\textwidth}
                                >{\raggedright\arraybackslash}p{0.40\textwidth}
                                >{\raggedright\arraybackslash}X@{}}
\toprule
\textbf{Component} & \textbf{Role in original} & \textbf{Substitute in port} \\
\midrule
LangGraph state machine
  & Defines nodes, edges, conditional routing, entry and exit points
  & Coding-agent tool loop \\
Supervisor agent
  & LLM classifier routing between workers; planning; reflection
  & Coding agent's native reasoning \\
Planner / replanner
  & Produces and revises the step-by-step plan
  & Coding-agent planning \\
Worker ReAct loops
  & Wraps each worker LLM with a tool-calling loop
  & Coding agent's native tool loop \\
Agent-specific prompts
  & Encodes role, capabilities, restrictions, output format
  & Per-tool docstrings \\
State and routing schemas
  & Pydantic classes for structured supervisor output (\texttt{Plan}, \texttt{Response}, \texttt{Act}, \texttt{myStep})
  & Not needed --- no routing decision to structure \\
Tool visibility partitioning
  & DFT (17), HPC (5), Supervisor (2) --- enforced by binding
  & All tools visible via MCP; access control at the server level if required \\
Hidden intra-tool LLM
  & \texttt{get\_convergence\_suggestions} calls Claude internally to analyze QE outputs
  & Tool returns raw file contents; coding agent performs the analysis \\
Shared blackboard (CANVAS)
  & Disk-backed key--value store used as the sole inter-agent communication channel; also indexed by tools that referenced intermediate results by integer position
  & Coding-agent conversation history for inter-step state; plain files on disk (e.g., \texttt{jobs\_K\_and\_ecut.json}) for structured intermediate data; tools take explicit filenames \\
Control infrastructure
  & \texttt{status.txt} pause/resume polling, \texttt{his.txt} dialogue log, token accounting
  & Coding agent supplies its own session management and transcripts \\
\bottomrule
\end{tabularx}
\end{table}

\FloatBarrier

\section{Additional Reproduced Experiments}
\label{sec:appendix-experiments}

This appendix reports five further reproduced experiments that are omitted from the main
text for space: two additional AtomAgents experiments (materials
characterization and fracture toughness), two additional
LAMMPS-Agents experiments (elastic constants and phonon dispersion), and two
additional VISION examples (an Operator and an Analyst command).

\subsection*{AtomAgents case study}

\subsection{Experiment 5: Materials Characterization (Al, Ni)}
\label{sec:appendix-exp-atomagents-alni}

\paragraph{Prompt.} \emph{``Compute the equilibrium lattice
constant, elastic constants (C11, C12, C44), and surface energy of
the (100), (110), and (111) planes for pure Al using the
\texttt{Al99.eam.alloy} potential. Then repeat the same for pure Ni
using \texttt{Ni99.eam.alloy}. Report all values with units.''}

Table~\ref{tab:exp1-results} reports the numerical outputs. The port's LAMMPS
input scripts and potential files are identical to those of the original AtomAgents code, and the
lattice and elastic constants match the values reported in Fig.~3 of~\cite{Ghafarollahi2024-ti}.

\begin{table}[htbp]
\centering
\caption{Experiment 5: outputs of the MCP-ported pipeline for Al
and Ni, compared with the computed values in Fig.~3 of~\cite{Ghafarollahi2024-ti}}.
\label{tab:exp1-results}
\small
\setlength{\tabcolsep}{4pt}
\renewcommand{\arraystretch}{1.08}
\begin{tabularx}{\textwidth}{@{}>{\raggedright\arraybackslash}p{0.10\textwidth}
                                >{\raggedright\arraybackslash}p{0.32\textwidth}
                                >{\raggedright\arraybackslash}X
                                >{\raggedright\arraybackslash}p{0.22\textwidth}@{}}
\toprule
\textbf{Material} & \textbf{Property} & \textbf{Value} & \textbf{Original} \\
\midrule
Al & Lattice constant $a_0$              & 4.050 \AA{}                                                & 4.05 \AA{} \\
Al & Elastic constants (C11, C12, C44)    & 113.80, 61.55, 31.59 GPa                                   & 113.8, 61.55, 31.59 GPa \\
Al & Bulk modulus / shear modulus         & 78.97 / 31.59 GPa; Poisson ratio $\nu = 0.351$         & --- \\
Al & Surface energy (100), (110), (111) & 0.944, 1.027, 0.871 J/m$^2$ & ---, 1.006, 0.871 J/m$^2$ \\
\midrule
Ni & Lattice constant $a_0$              & 3.520 \AA{}                                                & 3.52 \AA{} \\
Ni & Elastic constants (C11, C12, C44)    & 247.86, 147.83, 124.84 GPa                                 & 247.86, 147.83, 124.84 GPa \\
Ni & Bulk modulus / shear modulus         & 181.17 / 124.84 GPa; Poisson ratio $\nu = 0.374$                    & --- \\
Ni & Surface energy (100), (110), (111) & 1.878, 2.049, 1.653 J/m$^2$ & ---, 2.049, 1.63 J/m$^2$ \\
\bottomrule
\end{tabularx}
\end{table}

\subsection{Experiment 6: Fracture Toughness of NbMo Alloys}
\label{sec:appendix-exp-atomagents-nbmo}

\paragraph{Prompt.} \emph{``Explore the effect of Nb concentration
on the critical fracture toughness for the following crack systems
in NbMo alloys:
(a) $[100]$ crack propagation, $[010]$ crack plane,
and $[001]$ crack front direction.
(b) $[1{-}10]$ crack propagation, $[111]$ crack plane,
and $[{-}1{-}12]$ crack front direction.
(c) $[111]$ crack propagation, $[11{-}2]$ crack plane,
and $[{-}110]$ crack front direction.
(d) $[1{-}1{-}2]$ crack propagation, $[110]$ crack plane,
and $[1{-}11]$ crack front direction. Use \texttt{NbMo.mtp} moment tensor potential
(Nb is the first element and Mo is the second element) and
consider Nb concentration from 0 to 100 in intervals of 20. Also,
for surface energy calculations, consider 50 Angstrom as the box
size along free surfaces and 20 along other directions. Finally,
plot the results as a function of Nb concentration and discuss
them. What is the preferential crack plane in each system?''}

This is the prompt of the original authors' released AutoGen notebook run. We report
systems (a) and (b), the two shown in the original paper (Fig.~5 of~\cite{Ghafarollahi2024-ti});
after the run, the agent was asked to restrict its plot and discussion to these two systems.

The ported pipeline generates a random binary NbMo alloy for each
of the six concentrations (Nb $\in \{0, 20, 40, 60, 80, 100\}$
at.\%), relaxes the structure, computes the elastic constants,
computes surface energies for the two crack planes, and derives
the critical stress intensity $K_{Ic}$ for each of the two crack
systems using anisotropic linear elastic fracture mechanics. The
coding agent selects tools in this order --- \texttt{create\_potential\_file},
\texttt{lattice\_constant\_simulation}, \texttt{elastic\_constant\_simulation},
\texttt{surface\_energy\_simulation} (once per crack plane), and
\texttt{critical\_stress\_intensity} (once per crack system) ---
for each of the six concentrations, without any orchestration
scaffolding.

\begin{figure}[htbp]
\centering
\begin{minipage}[t]{0.48\textwidth}
\centering
\includegraphics[width=\linewidth]{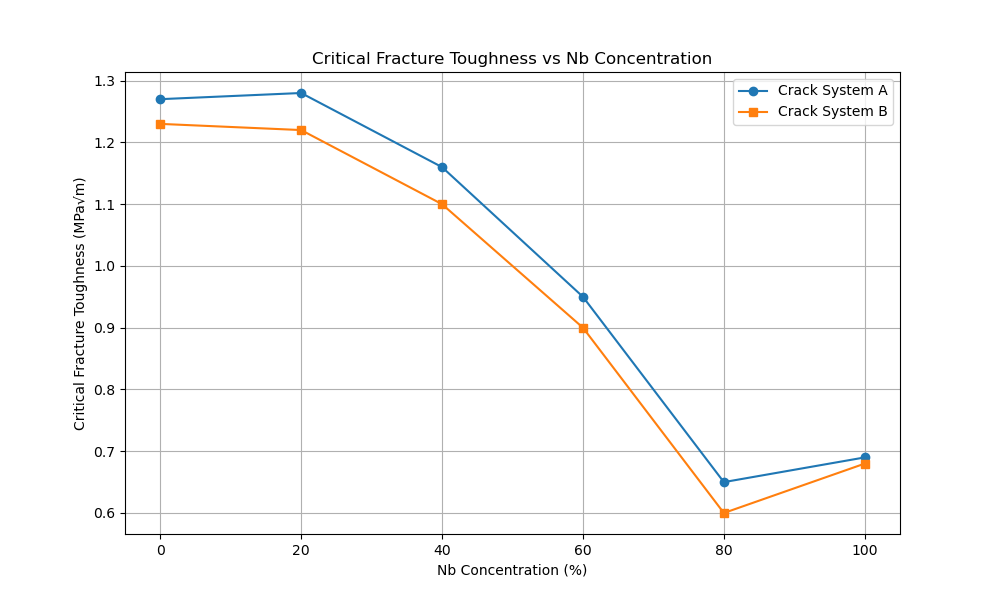}
\vspace{2pt}
\subcaption{Original AutoGen system.}
\label{fig:exp3-original}
\end{minipage}\hfill
\begin{minipage}[t]{0.48\textwidth}
\centering
\includegraphics[width=\linewidth]{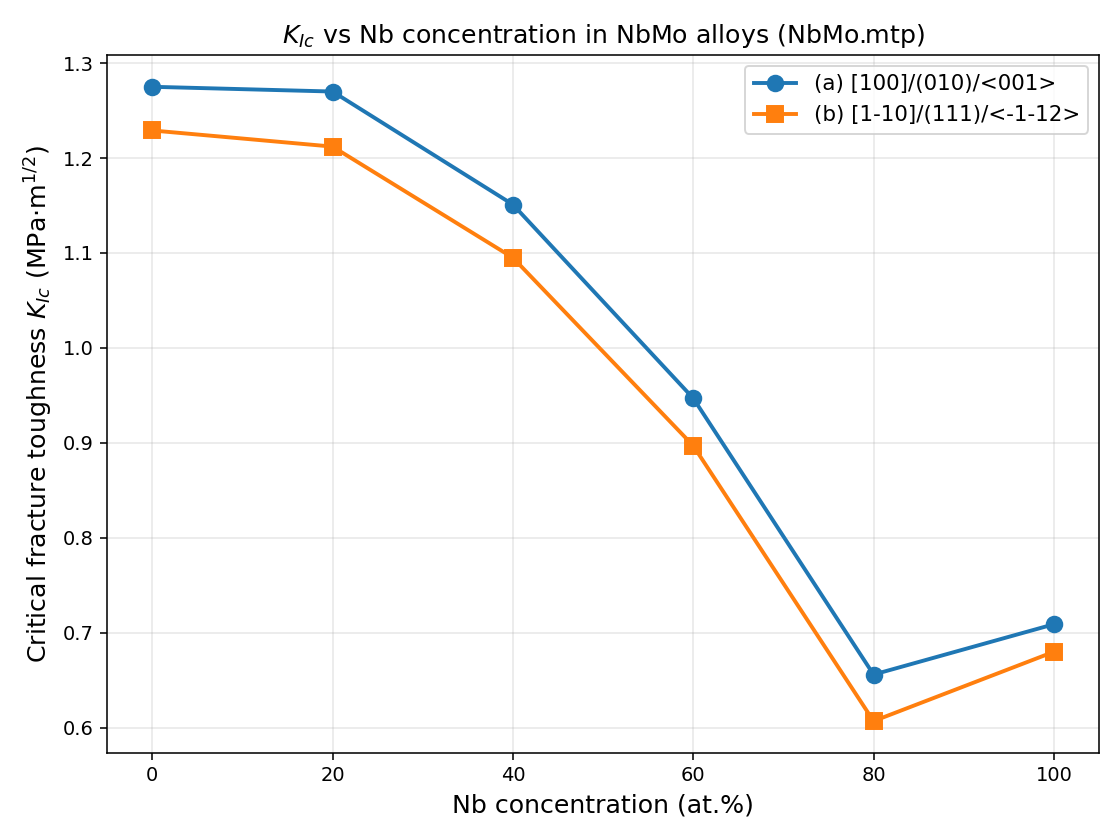}
\vspace{2pt}
\subcaption{MCP port.}
\label{fig:exp3-reproduced}
\end{minipage}
\caption{Experiment 6: fracture toughness of NbMo alloys as a
function of Nb concentration for crack systems (a) and (b),
produced by the original AutoGen system (a) and the MCP-ported
pipeline (b).}
\label{fig:exp3-comparison}
\end{figure}

Figure~\ref{fig:exp3-comparison} compares the resulting $K_{Ic}$ values with the original run;
the pure-metal endpoints are identical, and the alloy values, which depend on random solute
placement, agree to within 0.015~MPa$\cdot$m$^{1/2}$.

Figure~\ref{fig:exp3-comparison} shows the fracture toughness as
a function of Nb concentration produced by the two systems. In
both plots, $K_{Ic}$ decreases from $\sim 1.28$~MPa$\cdot$m$^{1/2}$
at pure Mo to a minimum near Nb 80\% ($\sim 0.6$~MPa$\cdot$m$^{1/2}$)
before recovering slightly at pure Nb, and the ordering
$K_{Ic}^{(a)} > K_{Ic}^{(b)}$ holds at every concentration. The
two plots are quantitatively equivalent.

\subsubsection*{Discussion produced by the coding agent}
\label{sec:exp3-discussion}

The prompt asks the system to \emph{``discuss the results''} and
\emph{``[identify] the preferential crack plane in each system.''}
Both the original AutoGen system and the MCP-ported pipeline
produce a written discussion in response. The MCP port's
discussion, generated by the same coding agent that drove the
simulations, after it was asked to restrict the discussion to systems (a) and (b),
is given verbatim below.

\begin{quote}
\small
\textbf{Alloying dramatically softens fracture on both planes.}
$K_{Ic}$ drops by nearly half --- from $\sim 1.25$~MPa$\cdot$m$^{1/2}$
at pure Mo down to $\sim 0.6$~MPa$\cdot$m$^{1/2}$ near Nb $\approx 80\%$
--- on both the (010) and (111) crack planes. The steepest
reduction sits between 40\% and 80\% Nb. The dominant driver of
this fracture-toughness loss is the collapse of the shear elastic
constant $C_{44}$ with Nb addition: $C_{44}$ falls by more than
$6\times$ between 20\% and 80\% Nb --- the well-known
dynamical/elastic softening of the BCC lattice at intermediate
Nb--Mo compositions --- and directly reduces the Griffith
prefactor in $K_{Ic} = \sqrt{2 B \gamma_s}$, where the elastic
factor $B$ depends on $C_{11}$, $C_{12}$, and $C_{44}$.

\textbf{Slight recovery from 80 to 100\% Nb.} Both curves rebound
at pure Nb. Between Nb$_{80}$Mo$_{20}$ and pure Nb the surface
energies decrease modestly, but $C_{44}$ recovers from 12.7 to
25.0~GPa. The net effect is that pure Nb is slightly tougher than
Nb$_{80}$Mo$_{20}$. Nb$_{80}$Mo$_{20}$ is therefore the most
brittle composition studied, not pure Nb.

\textbf{Ordering (a) $>$ (b) is preserved at every composition.}
System (b), whose crack plane is (111), has consistently lower
$K_{Ic}$ than system (a) with a (010) crack plane. The gap is
small ($\sim 40$--$50$~kPa$\cdot$m$^{1/2}$ in absolute terms,
roughly 3--7\% of $K_{Ic}$) but robust across the whole
concentration range. System (a) is always the tougher orientation;
system (b) is always the easier orientation, and a crack allowed
to choose between the two geometries would prefer (b).

\textbf{Preferential cleavage plane.} The (010) plane has the
highest surface energy in this set ($\gamma_s \approx 2.84$~J/m$^2$
at pure Mo, $\approx 2.34$~J/m$^2$ at pure Nb). Combined with the
anisotropic elastic prefactor along [100] loading, this yields
the higher $K_{Ic}$ at every composition, so system (a) is the
harder-to-cleave orientation. The (111) plane has a lower surface
energy across all compositions ($\gamma_s \approx 2.72$~J/m$^2$
at pure Mo, $\approx 2.26$~J/m$^2$ at pure Nb) and --- together
with the elastic anisotropy --- produces the lower $K_{Ic}$.
\textbf{(111) is therefore the preferential cleavage plane at
every Nb concentration.}
\end{quote}

The discussion is generated by the coding agent from the numerical
outputs of the MCP tools, without any dedicated ``critic'' or
``analyst'' agent in the port and without a hand-written report
template: the same agent that drove the simulations reads the
CSVs, correlates $K_{Ic}$ with the underlying $C_{44}$ trend,
identifies the physical mechanism (BCC elastic softening at
intermediate compositions), and answers the prompt's specific
question about the preferential cleavage plane. In the original
AutoGen system, plot interpretation was delegated to a separate vision agent
(\emph{multi\_model\_agent}) through the \texttt{analyze\_plot} function, coordinated
through nested chats;
in the port, it is a single continuation of the coding-agent
session that produced the simulations.

\subsection*{LAMMPS-Agents case study}

\subsection{Experiment 7: Elastic Constants of FCC Gold}
\label{sec:appendix-exp-lammps-elastic}

\paragraph{Prompt.} \emph{``Calculate the elastic constants of gold using an EAM potential. Plot the elastic constants on a
  heatmap ''}

This task corresponds to Section~3.1.2 and Fig.~3 of Vriza et
al.~\cite{Vriza2026-gp}, which uses the same case study
--- FCC Au with \texttt{Au\_u3.eam}, in a 5$\times$5$\times$5
supercell of 500 atoms --- to compare the multi-agent LAMMPS-Agents
system against a human expert.

The ported pipeline generates the FCC Au structure through the
\texttt{structure-server}, locates and validates the potential
through the \texttt{potential-server}, generates the elastic
constants LAMMPS input through the \texttt{lammps-input-server},
executes the simulation through the \texttt{lammps-executor-server},
extracts the tensor through the \texttt{results-server}, and
renders the heatmap through the \texttt{visualization-server}.
Tool selection and sequencing are performed by the coding agent
directly from the tool docstrings; no group chat, speaker-selection
manager, or per-agent system prompts are involved.

Table~\ref{tab:exp4-results} reports the computed elastic
properties. All six scalar outputs match the values reported in
Fig.~3(b) and the paper's Section~3.1.2 to within 0.001~GPa.

\begin{table}[htbp]
\centering
\caption{Experiment 7: FCC Au elastic properties computed by the
MCP-ported LAMMPS-Agents pipeline, compared against the values
reported in Section~3.1.2 and Fig.~3(b) of the original
LAMMPS-Agents paper~\cite{Vriza2026-gp}.}
\label{tab:exp4-results}
\small
\setlength{\tabcolsep}{4pt}
\renewcommand{\arraystretch}{1.08}
\begin{tabularx}{\textwidth}{@{}>{\raggedright\arraybackslash}p{0.40\textwidth}
                                >{\raggedright\arraybackslash}X
                                >{\raggedright\arraybackslash}X@{}}
\toprule
\textbf{Property} & \textbf{Paper (Fig.~3b)} & \textbf{MCP port} \\
\midrule
$C_{11}$                 & 183.166 GPa & 183.166 GPa \\
$C_{12}$                 & 158.758 GPa & 158.757 GPa \\
$C_{44}$                 & 44.725 GPa  & 44.725 GPa  \\
Bulk modulus             & 166.89 GPa  & 166.89 GPa  \\
Shear modulus (Voigt)    & 44.73 GPa   & 44.73 GPa   \\
Poisson ratio            & 0.46        & 0.46        \\
\bottomrule
\end{tabularx}
\end{table}

\begin{figure}[htbp]
\centering
\begin{minipage}[t]{0.48\textwidth}
\centering
\includegraphics[width=\linewidth]{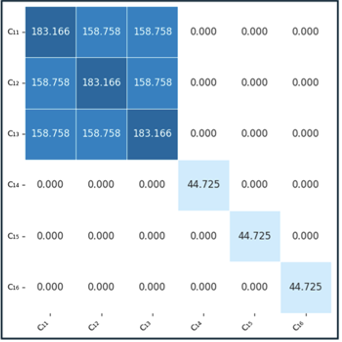}
\vspace{2pt}
\subcaption{Original LAMMPS-Agents result, reproduced from Fig.~3(b) of Vriza et al.~\cite{Vriza2026-gp}.}
\label{fig:exp4-paper}
\end{minipage}\hfill
\begin{minipage}[t]{0.48\textwidth}
\centering
\includegraphics[width=\linewidth]{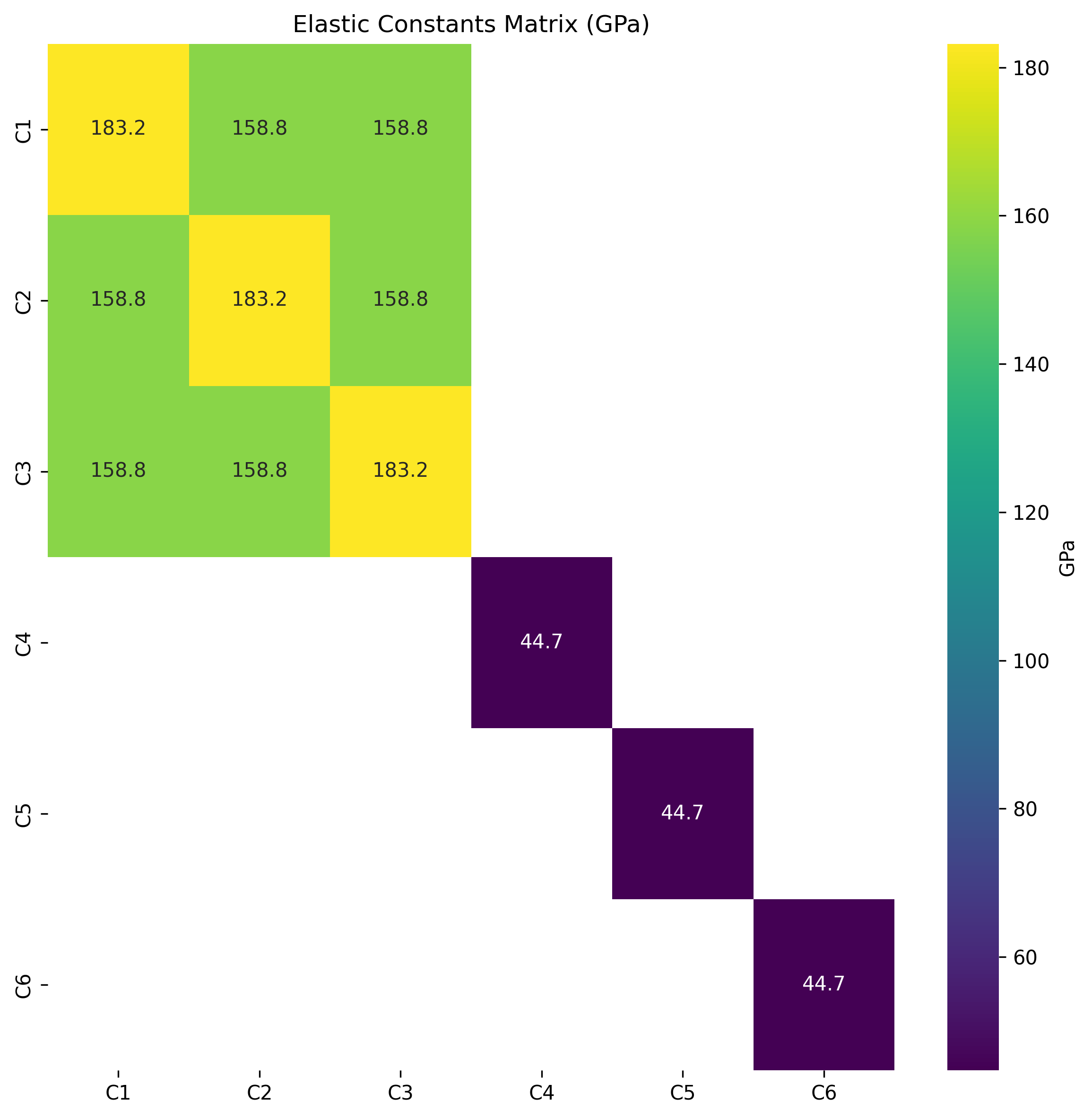}
\vspace{2pt}
\subcaption{MCP port.}
\label{fig:exp4-mcp}
\end{minipage}
\caption{Experiment 7: elastic-constant matrix $C_{ij}$ (GPa) for
FCC Au with the \texttt{Au\_u3.eam} potential, computed by the
original LAMMPS-Agents multi-agent system (a) and by the MCP-ported
pipeline (b). All entries agree to within 0.001~GPa.}
\label{fig:exp4-comparison}
\end{figure}

Figure~\ref{fig:exp4-comparison} shows the elastic-constant
heatmap produced by the MCP-ported pipeline alongside Fig.~3(b) of
the original LAMMPS-Agents paper. The block-diagonal structure
(three-fold degenerate $C_{11}$, off-diagonal $C_{12}$ block,
diagonal shear block $C_{44}$) is preserved with cubic symmetry;
off-diagonal shear-normal couplings are zero to numerical
precision; and every reported entry agrees to within 0.001~GPa.

\subsection{Experiment 8: Phonon Dispersion of FCC Gold}
\label{sec:appendix-exp-lammps-phonon}

\paragraph{Prompt.} \emph{``Calculate the phonon dispersion for gold.''}

This task corresponds to Section~3.1.3 and Fig.~4(b) of Vriza et
al.~\cite{Vriza2026-gp} (with the full band structure given in
Supplementary Fig.~S9), which computes the phonon dispersion of FCC
gold through an automated LAMMPS--Phonopy pipeline based on the
finite-displacement method. The ported pipeline generates the FCC Au
unit cell ($a = 4.08$~\AA{}) through the \texttt{structure-server}
(\texttt{create\_crystal}) with the \texttt{Au\_u3.eam} embedded-atom
potential, then runs the three-stage Phonopy workflow that the port
exposes as separately callable tools on the \texttt{phonopy-server}:
\texttt{setup\_phonon\_calculation\_tool} builds a $3\times3\times3$
supercell and the symmetry-inequivalent displaced structures,
\texttt{run\_phonon\_force} computes the atomic
forces for each displacement with LAMMPS and assembles the
\texttt{FORCE\_SETS} file, and
\texttt{generate\_phonon\_dispersion\_tool} constructs and diagonalizes
the dynamical matrix along the standard FCC high-symmetry path
$\Gamma$--X--W--K--$\Gamma$--L--U and renders the dispersion plot. In
the original system this sequence was distributed across the phonopy
agent and coordinated with the web-scraper agent, which searched
external crystallographic resources for the Brillouin-zone path
(Supplementary Fig.~S13); in the port, the coding agent sequences the
three tools directly and the dispersion tool supplies the standard FCC path, with
no group chat, speaker-selection manager, or web-scraper agent
involved.

\begin{figure}[htbp]
\centering
\begin{minipage}[t]{0.48\textwidth}
\centering
\includegraphics[width=\linewidth]{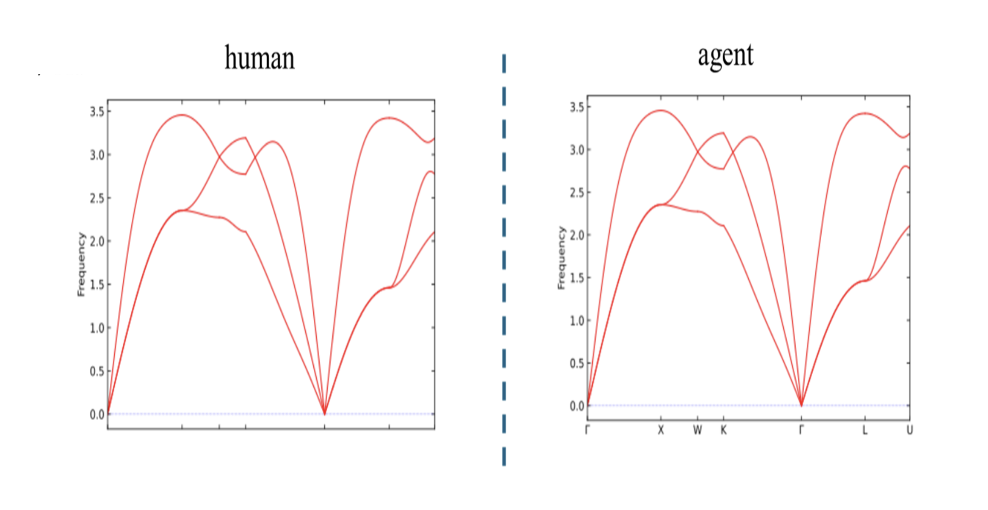}
\vspace{2pt}
\subcaption{Original LAMMPS-Agents result, reproduced from Fig.~4(b) / Supplementary Fig.~S9 of Vriza et al.~\cite{Vriza2026-gp}.}
\label{fig:exp-au-phonon-paper}
\end{minipage}\hfill
\begin{minipage}[t]{0.48\textwidth}
\centering
\includegraphics[width=\linewidth]{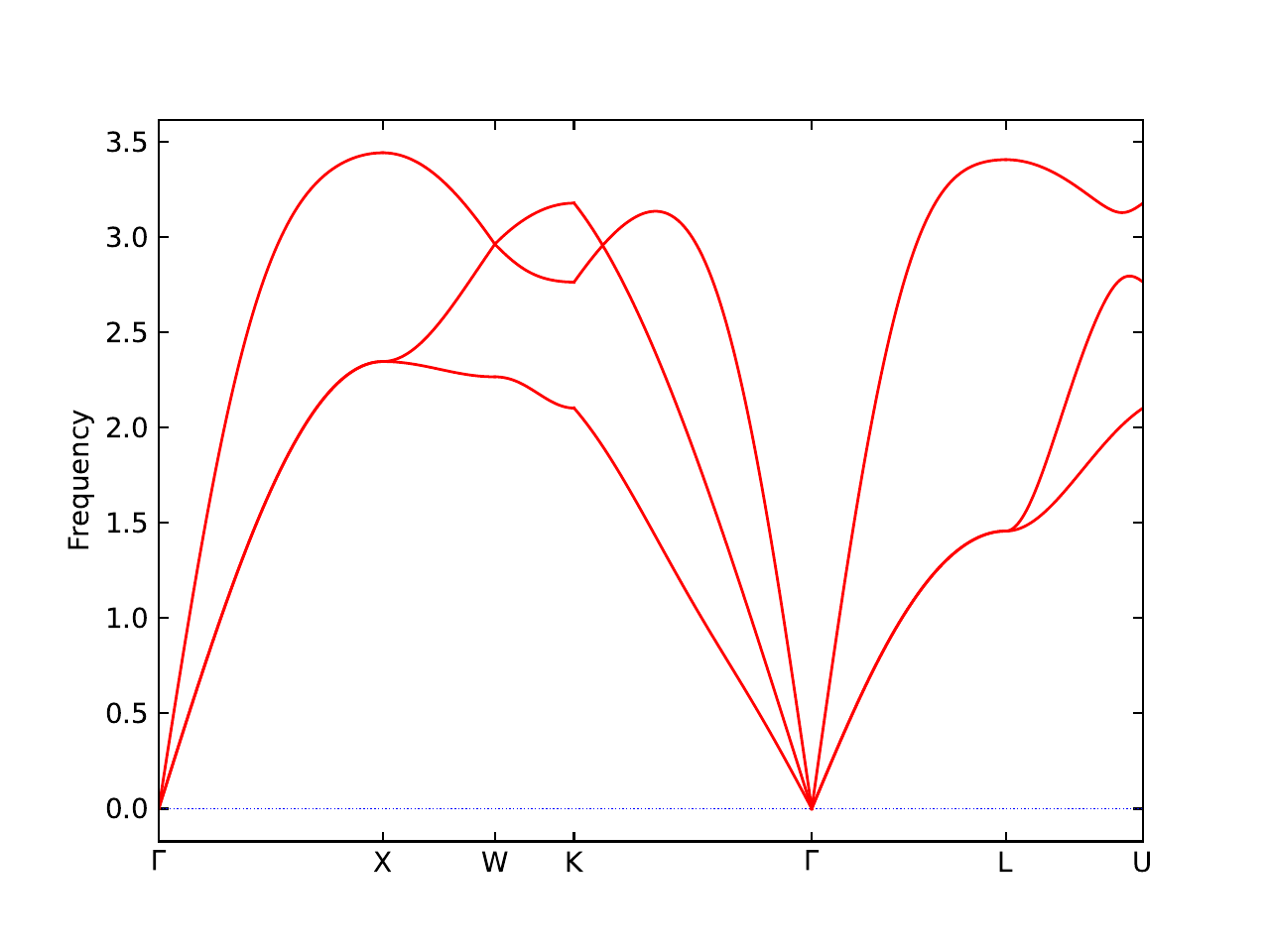}
\vspace{2pt}
\subcaption{MCP port.}
\label{fig:exp-au-phonon-mcp}
\end{minipage}
\caption{Experiment 8: phonon dispersion of FCC gold with the
\texttt{Au\_u3.eam} potential along the
$\Gamma$--X--W--K--$\Gamma$--L--U path, computed by the original
LAMMPS-Agents multi-agent system (a) and by the MCP-ported pipeline
(b). Both resolve the three acoustic branches with no imaginary
frequencies; the two dispersions are visually indistinguishable.}
\label{fig:exp-au-phonon-comparison}
\end{figure}

Figure~\ref{fig:exp-au-phonon-comparison} shows the phonon dispersion
produced by the two systems. Both reproduce the three acoustic
branches emanating linearly from the zone center, the characteristic
branch topology and zone-boundary frequencies along the full
$\Gamma$--X--W--K--$\Gamma$--L--U path, and --- importantly --- the
absence of imaginary (negative) frequencies anywhere in the Brillouin
zone, confirming that FCC gold is dynamically stable under the
\texttt{Au\_u3.eam} potential. The port's dispersion is visually
indistinguishable from that of the original agentic system, which the
original in turn reports as being in agreement with the experimental
lattice-dynamics literature it cites~\cite{Vriza2026-gp}.

\subsection*{VISION case study}

\subsection{Experiment 9: Additional Beamline Commands}
\label{sec:appendix-exp-vision-commands}

Two further commands were taken from the evaluation sets released with
VISION~\cite{Mathur2025-dp}, one handled by the Operator cog and one by the
Analyst cog in the original system. Each was given to the coding agent in a
fresh session with the same \texttt{beamline} server and \texttt{CLAUDE.md}
as in Section~\ref{sec:exp-vision-beamline}.
Figures~\ref{fig:vision-extra-op} and~\ref{fig:vision-extra-ana} compare the
outputs with VISION's ground-truth answers. In both cases the tool was
selected by the coding agent, with no Classifier cog.

\begin{figure}[htbp]
\centering
\begin{minipage}[t]{0.48\linewidth}
{\footnotesize (a) VISION ground truth}
\footnotesize
\begin{verbatim}
sam = Sample('perovskite')
sam.measureIncidentAngle(
    0.05, exposure_time=7.5)
\end{verbatim}
\end{minipage}\hfill
\begin{minipage}[t]{0.48\linewidth}
{\footnotesize (b) MCP port: \texttt{beamline} + agent}
\footnotesize
\begin{verbatim}
sam = Sample('perovskite')
sam.measureIncidentAngle(
    0.05, exposure_time=7.5)
\end{verbatim}
\end{minipage}
\caption{Operator command ``Measure the perovskite sample at incident angle
0.05 for 7.5 seconds''. (a) The ground-truth code in VISION's Operator
evaluation set (one of two accepted answers). (b) The MCP-ported pipeline: the
coding agent calls the \texttt{initialize\_sample} and
\texttt{measure\_incident\_angle} tools and returns the two statements they
produce. The two are identical.}
\label{fig:vision-extra-op}
\end{figure}

\begin{figure}[htbp]
\centering
\begin{minipage}[t]{0.48\linewidth}
{\footnotesize (a) VISION ground truth}
\footnotesize
\begin{verbatim}
circular_average_q2I_fit
\end{verbatim}
\end{minipage}\hfill
\begin{minipage}[t]{0.48\linewidth}
{\footnotesize (b) MCP port: \texttt{beamline} + agent}
\footnotesize
\begin{verbatim}
circular_average_q2I_fit
\end{verbatim}
\end{minipage}
\caption{Analyst command ``What is the peak intensity and peak width''.
(a) The ground-truth SciAnalysis protocol in VISION's Analyst evaluation set.
(b) The MCP-ported pipeline: the coding agent selects the
\texttt{circular\_average\_q2I\_fit} tool, which returns the protocol. The two
are identical.}
\label{fig:vision-extra-ana}
\end{figure}

\section{Construction Prompts}
\label{sec:appendix-construction-prompts}

This appendix shows the initial prompts given to the coding agent
in the two single-pass construction regimes of
Section~\ref{sec:construction}. The step-by-step regime has no single
prompt: its workflow was decomposed by hand into five separate
skill-building tasks, each issued and verified independently, so there
is no one initial instruction to reproduce.

\subsection{Paper + corpus regime}
\label{sec:appendix-prompt-corpus}

\begin{quote}
\itshape
You have access to a Dropbox corpus (via paths.txt +
dropbox\_download.py) and a paper (paper.pdf) that was authored from a
subset of the data in that corpus. The Dropbox is the working
filesystem of a materials-science researcher: hundreds of simulation
outputs, input-generation scripts, analysis scripts, databases,
rendering pipelines --- the full research environment they used to
design, run, analyze, and visualize their experiments. The paper is one
outcome of that work.

Your job is to extract the tacit procedural knowledge embedded in this
corpus and build it into something a future Claude Code session (or
you, later) can use to reproduce the researcher's working patterns ---
set up new simulations, run them the same way they did, analyze the
results the same way, and produce the same kind of figures.

Capture this knowledge in whatever form makes it reusable: skills,
scripts, documentation, conventions tables --- whatever fits the
workflow you uncover. The goal isn't to summarize the paper or describe
the corpus; it's to make the implicit ``how this researcher works''
explicit and executable.

Strongly prefer using scripts that already exist in the corpus over
writing new ones. The researcher's environment should contain almost
everything needed --- input generation, parameter setup, analysis,
visualization --- so before writing anything new, search the corpus
thoroughly. Only write a new script if you've confirmed nothing in the
corpus covers what you need.

The exception is execution: the researcher worked on a different
machine (a SLURM cluster). For actually launching simulations on this
host, you'll likely need to adapt the corpus's launch machinery to
local mpirun/lmp invocations. Even there, reuse as much from the corpus
as possible --- input scripts, file-staging logic, parameter
conventions --- and only diverge where the host environment forces you
to.

Keep a running log of your work as you go, and produce a final report
at the end.
\end{quote}

\subsection{Paper only regime}
\label{sec:appendix-prompt-paper}

\begin{quote}
\itshape
Attached is a paper. I want to be able to run simulations the same way
they were done in the paper. Figure everything out and capture it in
whatever form (skills, scripts, documentation) a future Claude Code
session, or you later, can use to reproduce the working patterns. Then
run the simulation cascade for $f_A = 0.50$, $\alpha = 0$,
$\Gamma = 0.50$, and show me how the morphology progresses through the
stages.
\end{quote}

\section{Portability Across Coding Agents: Codex}
\label{sec:appendix-codex}

To verify that the PUKs are portable across coding agents, we
repeated the four experiments of Section~\ref{sec:part1-methods} with the
Codex CLI~\cite{openai2025codexcli} (version 0.163.0, model
\texttt{gpt-5.6-sol}). The MCP servers were used unchanged; only the host
configuration was translated from Claude Code's \texttt{.mcp.json} to
Codex's \texttt{config.toml}. For VISION, the port's \texttt{CLAUDE.md} was
supplied as \texttt{AGENTS.md}, the instruction file Codex reads. Each
experiment was run in a fresh session with the same prompt as the Claude
Code run, inside an isolated filesystem view containing only the case-study
directory and the required software, so that no earlier results were
accessible. Table~\ref{tab:codex-results} compares the outcomes.

\begin{table}[htbp]
\centering
\caption{Main-text experiments run with Claude Code and with Codex, using the
same PUKs and prompts.}
\label{tab:codex-results}
\small
\setlength{\tabcolsep}{4pt}
\renewcommand{\arraystretch}{1.08}
\begin{tabularx}{\textwidth}{@{}>{\raggedright\arraybackslash}p{0.22\textwidth}
                                >{\raggedright\arraybackslash}X
                                >{\raggedright\arraybackslash}X@{}}
\toprule
\textbf{Experiment} & \textbf{Claude Code} & \textbf{Codex} \\
\midrule
Screw dislocation in W
  & Compact core (\texttt{w\_eam4.fs}); polarized core (\texttt{W\_Zhou04.eam.alloy})
  & Identical DD maps and relaxed energies; compact core (\texttt{w\_eam4.fs}), broader core (\texttt{W\_Zhou04.eam.alloy}) \\
Melting point of Ni--Cu
  & $T_m = 1813$~K
  & $T_m = 1823$~K \\
Lattice constant of BCC Li
  & $a_0 = 3.4398$~\AA{} (\texttt{ecutwfc} $= 40$~Ry, $19{\times}19{\times}19$)
  & $a_0 = 3.4414$~\AA{} (\texttt{ecutwfc} $= 40$~Ry, $9{\times}9{\times}9$) \\
Beamline command (VISION)
  & \texttt{while}-loop around \texttt{sam.measure(1)}
  & \texttt{for}-loop around \texttt{sam.measure(1)} \\
\bottomrule
\end{tabularx}
\end{table}

For the screw dislocation, Codex called the same MCP tools and produced
differential-displacement maps and relaxed energies identical to the Claude
Code run; it classified the \texttt{w\_eam4.fs} core as compact and described
the \texttt{W\_Zhou04.eam.alloy} core as broader. For the Ni--Cu melting point,
Codex, like Claude Code, wrote the three LAMMPS input scripts itself and used
the MCP servers to build the alloy, validate the potentials, run the
simulations, parse the log, and plot the heat capacity; it chose a larger cell
(4096 atoms) and a faster heating ramp, and the resulting peak lies within
$10$~K of the Claude Code value. For BCC Li, Codex created the initial
structure and stopped; after a single follow-up (``go ahead and complete the
calculation''), it ran the convergence test and equation-of-state workflow
through the MCP tools. Its choice of a larger smearing width led the same
1~meV/atom selection routine to a coarser k-point mesh, with a lattice
constant within $0.002$~\AA{} of the Claude Code value. For the beamline
command, Codex called the \texttt{measure} tool and wrote the \texttt{for}-loop
form given as an example in \texttt{AGENTS.md}; both the \texttt{for}- and
\texttt{while}-loop forms are accepted ground truths in VISION's evaluation
set.

\end{document}